\documentclass[usenatbib]{mnras}
\usepackage[T1]{fontenc}

\usepackage{graphicx}
\usepackage{amsmath}
\usepackage{amssymb}
\usepackage{verbatim}
\usepackage{orcidlink}
\usepackage{bm}
\newcommand{\Msun}{M_{\odot}}

\newcommand{\age}{\mathrm{age}}
\newcommand{\unit}[1]{\,\mathrm{#1}}

\newcommand{\dd}{\mathrm{d}}

\usepackage{colortbl}
\usepackage[dvipsnames]{xcolor}

\definecolor{texas}{HTML}{BF5700}

\title[Star Clusters in CampFIRE]{CampFIRE: massive, bound star clusters dominate star formation in simulated high-redshift galaxies}
\author[Painter et al.]{%
Connor A. Painter\orcidlink{0000-0002-3531-4806},$^{1,2}$\thanks{E-mail: connor.painter@austin.utexas.edu}
Jenna Samuel\orcidlink{0000-0002-8429-4100},$^{1,2}$
Michael Boylan-Kolchin\orcidlink{0000-0002-9604-343X},$^{1,2,3}$
Marta Reina-Campos\orcidlink{0000-0002-8556-4280},$^4$\newauthor
Robert Feldmann\orcidlink{0000-0002-1109-1919},$^5$
Jorge Moreno\orcidlink{0000-0002-3430-3232},$^6$
Xuejian Shen\orcidlink{0000-0002-6196-823X},$^7$
James S. Bullock\orcidlink{0000-0003-4298-5082}$^8$\\
$^{1}$Department of Astronomy, The University of Texas at Austin, 2515 Speedway, Stop C1400, Austin, TX 78712-1205, USA\\
$^2$Cosmic Frontier Center, The University of Texas at Austin, Austin, TX 78712, USA\\
$^3$Weinberg Institute for Theoretical Physics, The University of Texas at Austin, Austin, TX 78712, USA \\
$^4$Instituto Galego de Física de Altas Enerxías,
Universidade de Santiago de Compostela, 15782 Santiago de Compostela, Galicia\\ 
Spain \\
$^5$Department of Astrophysics, University of Zurich, Zurich CH-8057, Switzerland \\
$^6$Department of Physics and Astronomy, Pomona College, Claremont, CA 91711, USA \\
$^7$Center for Astrophysics $|$ Harvard $\&$ Smithsonian, 60 Garden Street, Cambridge, MA 02138, USA,\\
MA 02139, USA \\
$^8$Department of Physics and Astronomy, University of Southern California, Los Angeles, CA 90089, USA
}

\date{Accepted XXX. Received YYY; in original form ZZZ}
\pubyear{2026}

\begin{document}
\label{firstpage}
\pagerange{\pageref{firstpage}--\pageref{lastpage}}
\maketitle

  
\begin{abstract}
    Theoretical expectations and recent observational results point to an increasing contribution of massive, bound clusters to star formation as gas surface densities increase, a condition expected to be common in galaxies at cosmic dawn. We analyze $1488$ bound star clusters with masses of $M_{\rm cl} \gtrsim 4 \times 10^4\,M_\odot$ (corresponding to $\ge 50$ particles) identified at $9 \lesssim z \lesssim 20$ in CampFIRE-800, a cosmological simulation of galaxy formation implementing FIRE-3 physics over a ($5\,{\rm comoving\,Mpc})^3$ volume. Cluster initial masses ($M_{\mathrm{cl}} = 10^4\mathrm{-}10^7\,M_{\odot}$), age spreads ($\sigma_{\mathrm{age}} = 0.2\mathrm{-}5\,\mathrm{Myr}$), and sizes ($R_{\mathrm{cl},50} = 1\mathrm{-}10\,\mathrm{pc}$) are consistent with recent observations of high-$z$ compact single-burst star clusters and expected progenitors of local metal-poor globular clusters. The simulated clusters are long-lived: $79\%$ of identified clusters survive to the simulation end at $z=8.9$ (with a corresponding maximum age of $\sim 350\unit{Myr}$). Simulation-wide, star formation is dominated by massive, bound clusters: 72\% of $z>9$ star formation originates in clusters with $M_{\mathrm{cl}} \ge 4 \times 10^4\,M_{\odot}$ and 48\% comes from clusters with $M_{\mathrm{cl}} \ge 10^6\,M_{\odot}$. The global cluster mass function has a shallow slope of $\beta \approx -1.23 \pm 0.04$ and truncation mass of $M_{\mathrm{crit}} \approx 3 \times 10^6\,M_{\odot}$. 
    Intriguingly, $\gtrsim 50\%$ of star formation before $z=11$ occurs in isolated star-cluster-like dwarf galaxies, which have similar physical properties to clusters in other galaxies but occupy their own dark matter halo. These results underscore the importance of understanding clustered star formation in systems with high gas surface densities when interpreting observations of high-redshift galaxies.\\
\end{abstract}


\section{Introduction}
\label{sec:introduction}

Massive, bound star clusters are expected to be abundant and highly influential in high-redshift galaxies, yet many details about their nature remain obscure \citep{kruijssen2012,kruijssen2015,grudic2018,ma2020,polak2024}. Observations and theory agree that the density and pressure of interstellar star-forming gas increase with redshift, and thus the conditions for rapid formation of massive, gravitationally self-bound star clusters should be common in early galaxies \citep{carlberg2002,kravtsov2005,faucher-giguere2013,kruijssen2015,cullen2016,tacconi2018,krumholz2018}. Furthermore, ancient globular clusters (GCs) are observed throughout the local Universe as a distinctly dense, massive population of star clusters, pointing to an era of enhanced cluster formation in the past \citep{peebles1968,fall1985,elmegreen1997,brodie2006}. High-redshift clusters are expected to contribute significantly to the rapid emergence of massive, luminous galaxies \citep{dekel2023,katz2024,li2024,chen2026a}, nuclear star clusters and Little Red Dots \citep{garcia2025,bellovary2025,dekel2026}, metal enrichment of the interstellar and intergalactic medium \citep{strickland2009,lahen2023}, and cosmic reionization \citep{ricotti2002,boylan-kolchin2018,ma2021}. Stellar collisions in the dense cores of high-redshift clusters could yield extremely massive stars with exotic enrichment patterns \citep{portegieszwart2004,vergara2025}, massive black holes \citep{sakurai2017,rantala2025,dekel2025,vergara2026}, and subsequent gravitational waves \citep{ye2024,kou2024}. Therefore, accurate predictions of the abundance, formation sites, and properties of high-redshift star clusters are integral to fully understanding early galaxy evolution.

In local-Universe observations, star clusters can be spatially resolved in their host galaxies, but at cosmological distances ($z \gtrsim 1$) they are $1\mathrm{-}2$ orders of magnitude more compact than the resolution limits of the \textit{James Webb Space Telescope} \citep[JWST,][]{rieke2023,adamo2024a}. The exceptions are rare cases of extreme gravitational lens magnification, in which the brightest star clusters can be distinguished within high-redshift host galaxies \citep[e.g.,][]{claeyssens2026b}. Strongly-lensed galaxies have yielded insights into the physical properties of bright star clusters at $z \gtrsim 5$, such as high masses ($M_{\mathrm{cl}}=10^5\mathrm{-}10^7\,\Msun$), extremely high surface densities ($\Sigma_{\star}\gtrsim 10^4\,\Msun\unit{pc}^{-2}$), and young ages ($\mathrm{age}<100\unit{Myr}$) \citep{mowla2022, claeyssens2023, vanzella2023b, messa2024, mowla2024a, vanzella2024, bradac2025, claeyssens2025, fujimoto2025, messa2025, nakane2026, abdurrouf2026, claeyssens2026b}. However, directly-resolved clusters only account for the bright end of the cluster luminosity function in a small subset of high-redshift galaxies. With such limited information, estimating the global distributions of cluster properties from direct detections alone is prone to large inaccuracies. 

To estimate star cluster contributions to high-redshift galaxies without resolved substructure, local-Universe correlations may be used to convert galaxy-scale properties to cluster population properties. Namely, the star formation rate surface density $\Sigma_{\mathrm{SFR}}$ has emerged as a galaxy-scale indicator of the concentration of star formation in rapid, compact starbursts. \citet{kruijssen2012} showed that $\Sigma_{\mathrm{SFR}}$ is related to the \textit{cluster formation efficiency} (CFE, or $\Gamma$), the fraction of ongoing star formation occurring in bound star clusters. Under a fiducial set of assumptions, \citet{kruijssen2012} provides a best-fit function for rough estimates of the $\Sigma_{\mathrm{SFR}}\mathrm{-}\Gamma$ relation,
\begin{equation}
\label{eq:cfe-vs-sigma-sfr}
    \Gamma = (1.15 + 0.6\,\Sigma_{\mathrm{SFR,0}}^{-0.4} + 0.05\,
    \Sigma_{\mathrm{SFR,0}}^{-1})^{-1}
\end{equation}
where $\Sigma_{\mathrm{SFR,0}} = \Sigma_{\mathrm{SFR}}/\Msun\unit{yr}^{-1}\unit{kpc}^{-2}$. For a typical star-forming galaxy in the local Universe with $\Sigma_{\mathrm{SFR,0}}=0.01$, Eq. \ref{eq:cfe-vs-sigma-sfr} predicts $\Gamma \approx 10\%$, while an intensely starbursting galaxy with $\Sigma_{\mathrm{SFR,0}}=10$ should see $\Gamma \approx 72\%$. This relation reproduces observed CFE values in nearby galaxies with $\Sigma_{\mathrm{SFR},0}$ between $10^{-3}$ and $10$, up to a factor of 2 or 3. At higher redshifts, star-forming galaxies are increasingly more compact and $\Sigma_{\mathrm{SFR}}$ is higher; \citet{shibuya2015} reports a mean $\Sigma_{\mathrm{SFR},0} > 1$ at $z \gtrsim 4$ for a large sample of galaxies observed with the \textit{Hubble Space Telescope}. Recently, JWST observations have extended the trend up to $z \sim 14$, with many early galaxies exhibiting extreme values of $\Sigma_{\mathrm{SFR,0}} > 100$, observed only in very rare cases in the local Universe \citep{morishita2024}. 

If Equation \ref{eq:cfe-vs-sigma-sfr} holds true in the early Universe, during which the majority of stellar mass is formed in galaxies with $\Sigma_{\mathrm{SFR},0} \gtrsim 1$, we would expect the majority of early star formation to occur in bound clusters. Using their theoretical model to estimate CFE values for a wide range of observed galaxies, \citet{kruijssen2012} estimates that the CFE should rise from $\Gamma \sim 3\mathrm{-}20\%$ in local galaxies to $\Gamma \sim 30\mathrm{-}80\%$ in $z \gtrsim 1$ galaxies. \citet{elmegreen2018} arrives at a similar result from present-day GC abundances, arguing that, if GCs formed at $z \gtrsim 2$ in a similar manner to young massive clusters observed in nearby galaxies, the CFE at $z \gtrsim 2$ must be $\Gamma \gtrsim 50\%$ to account for the present-day cosmic GC number density. 

Still, it is difficult to confirm these predictions with observations. \citet{claeyssens2025} computed the cluster mass fraction $f_{\star,\mathrm{cl}}$---the mass in star clusters divided by the total stellar mass, a quantity related to $\Gamma$---for $0.7<z<10$ galaxies in the Abell 2744 lensing field, and found median $f_{\star,\mathrm{cl}}=10\mathrm{-}50\%$ in different stellar mass bins between $M_{\star} = 10^7\mathrm{-}10^{10}\,\Msun$. Their measurements suggested a slight decrease in $f_{\star,\mathrm{cl}}$ with $M_{\star}$ and included several instances of $f_{\star,\mathrm{cl}} \approx 100\%$, especially at $M_{\star} < 10^9\,\Msun$. However, these measurements are highly uncertain: the identified clumps may be composed of many unresolved sub-clusters, and older clusters in the observed galaxies are not luminous enough in rest-frame ultraviolet bands to exceed JWST detection thresholds.

To provide context for these incomplete observations, high-resolution hydrodynamical simulations can be performed to predict cluster abundances, formation sites, and physical properties. In general, hydrodynamical simulations can follow the gravo-thermal evolution of gas clouds as they cool and collapse to form stars, which then influence their natal environment through stellar feedback. A simulation may follow a single molecular cloud \citep[e.g.,][]{grudic2021}, a galaxy with a natural population of molecular clouds \citep[e.g.,][]{lahen2020}, or a representative population of galaxies, each with their own star and star cluster formation \citep[e.g.,][]{joschko2024,wang2026}. Overall, simulations affirm that galaxy-scale CFE is elevated at high redshift, where gas-rich mergers increase gas densities and pressures \citep[][]{pfeffer2018,ma2020,lahen2020,grudic2023}. However, the \textit{global} contribution of massive, bound clusters to the cosmic star formation rate density (SFRD) remains difficult to simulate due to the wide range of physical scales that must be resolved. Pioneering work includes \citet{joschko2024}, in which they estimate the SFRD of $M_{\mathrm{cl}} > 10^5\,\Msun$ clusters from $z=10$ to $z=0$, finding a peak at $z\sim4$ and a fractional contribution of $\lesssim 10\%$ to the global SFRD at all times.

Here, we present the first analysis of star clusters in CampFIRE-800, a high-redshift ($z \gtrsim 9$) cosmological simulation presented in \citet{samuel2026}. CampFIRE-800 resolves the formation of hundreds of galaxies with stellar masses of $M_{\star} = 10^4\mathrm{-}10^8\,\Msun$ and SFR surface densities of $\Sigma_{\mathrm{SFR}} = 10^{-4}\mathrm{-}10^4\,\Msun\unit{yr}^{-1}\unit{kpc}^{-2}$ within a box of side length $L = 5$~comoving Mpc (cMpc). The baryonic mass resolution of $m_{\mathrm{baryon}} = 800\,\Msun$ is sufficient to resolve $M_{\mathrm{cl}} \gtrsim 4\times 10^4\,\Msun$ star clusters with at least $50$ star particles, and a minimum gas kernel size of $h_{\mathrm{gas}}^{\mathrm{min}}=0.1\unit{pc}$ allows for the formation of dense cluster cores up to $\Sigma_{\star,\mathrm{max}} \sim 10^5\,\Msun\unit{pc}^{-2}$. The large statistical sample of star-forming environments paired with sufficient resolution and state-of-the-art baryonic physics makes CampFIRE-800 a rich dataset for characterizing star cluster formation sites, formation times, physical properties (masses, sizes, etc.), and contributions to the global SFRD.

We organize this paper as follows. In Section \ref{sec:simulations}, we highlight the pertinent features of the CampFIRE-800 simulation for star cluster analysis. In Section \ref{sec:cluster_identification_and_tracking}, we introduce our algorithms for finding, tracking, and classifying star clusters from simulation snapshots. We present our results in two sections: we describe the distributions of cluster formation sites, formation times, and physical properties in Section \ref{sec:cluster-properties}, and quantify the galaxy-scale and global cluster formation efficiencies in Section \ref{sec:cfe}. Section \ref{sec:discussion} contains a discussion of these results, and Section \ref{sec:conclusions} gives a summary.

\section{Simulation}
\label{sec:simulations}

\begin{figure*}
    \centering
    \includegraphics[width=\textwidth]{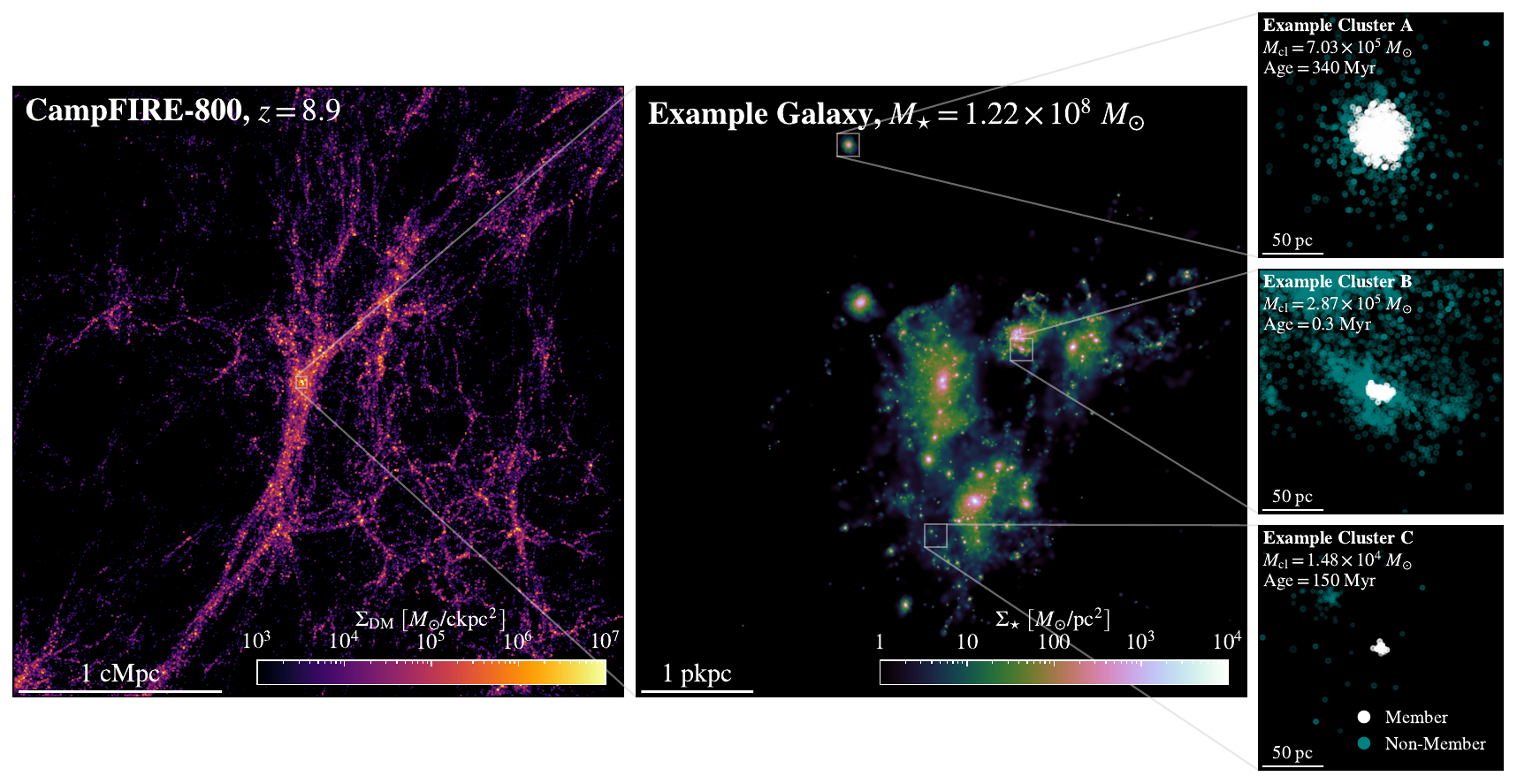}
    \caption{Dark matter and stellar mass surface density projections, zooming in from the CampFIRE-800 box (Mpc-scale) to individual star clusters (pc-scale). \textit{Left}: A $(3\unit{cMpc})^2$ projection, with depth of $0.5\unit{cMpc}$, of large-scale filamentary structure in the simulation box, colored by dark matter surface density $\Sigma_{\mathrm{DM}}$. \textit{Center}: The most massive galaxy ($M_{\star} = 1.2 \times 10^8\,\Msun$) in CampFIRE-800 at $z=8.9$. The galaxy is littered with dense, bound star clusters, each resolved with dozens to thousands of $800\,M_{\odot}$ star particles. \textit{Right}: Zoom-ins to three star clusters of varying age and mass selected from different regions of the galaxy in the center panel. Instead of color-mapped surface density, individual star particles are points colored by cluster membership, with member particles shown in white and all others in teal.}
    \label{fig:zoomzoomzoom}
\end{figure*}

\begin{table}
    \centering
    \begin{tabular}{|l|l|l|}
        \hline
        \hline
        CampFIRE-800 Parameters & Symbol/Unit & Value \\
        \hline
        Box Length (comoving) & $L/\mathrm{Mpc}$ & $5$ \\
        Particle Number & -- & $2 \times 1000^3$ \\
        Mass Resolution: Baryons & $m_{\mathrm{baryon}}/\Msun$ & $800$ \\
        Mass Resolution: Dark Matter & $m_{\mathrm{DM}}/\Msun$ & $4.7 \times 10^3$ \\
        Softening Length: Stars & $\varepsilon_{\star}/\mathrm{pc}$ & $2$ \\
        Softening Length: Dark Matter & $\varepsilon_{\mathrm{DM}}/\mathrm{pc}$ & $20$ \\
        Minimum Gas Kernel Size & $h_{\mathrm{gas}}^{\mathrm{min}}/\mathrm{pc}$ & $0.1$ \\
        Final Redshift & $z_{\mathrm{final}}$ & $8.9$ \\
        Final Cosmic Time & $t_{\mathrm{final}}/\mathrm{Myr}$ & $553$ \\
        Snapshot Cadence & $\Delta t/\mathrm{Myr}$ & $15$ \\
        \hline
        Redshift of First Stars & -- & 21.7 \\
        Number of Galaxies at $z_{\mathrm{final}}$\footnotemark & -- & 474 \\
        Most Massive Galaxy at $z_{\mathrm{final}}$ & $M_{\star}/\Msun$ & $1.2 \times 10^8$ \\
        \hline
        \hline
    \end{tabular}
\caption{Parameters of CampFIRE-800 \citep{samuel2026}, the simulation analyzed in this work. For context, select quantities measured from the simulation are provided in the lower block.}
\label{table:campfire-params}
\end{table}
\footnotetext{The number of galaxies with $M_{\star} > 10^5\,\Msun$ ($N_{\star} \gtrsim 125$).}

In this study, we analyze CampFIRE-800, a cosmological hydrodynamical simulation introduced as part of the BonFIRE suite in \cite{samuel2026}. 
CampFIRE-800 uses the meshless finite mass mode of the GIZMO hydrodynamics code \citep{hopkins2015} and the \citet{hopkins2023} version of the Feedback In Realistic Environments (FIRE) galaxy formation framework (\citealt{hopkins2014, hopkins2018, hopkins2023}; hereafter, FIRE-3) to evolve dark matter and gas from cosmological initial conditions at $z=99$ to $z_{\mathrm{final}} = 8.9$ ($t_{\mathrm{final}}=553\unit{Myr}$). 
The simulation parameters are listed in Table \ref{table:campfire-params}. It is initialized with $10^9$ dark matter particles and $10^9$ gas elements inside a box with side length $L = 5\unit{cMpc}$. The volume, which is a subregion of the larger BonFIRE simulation, is large enough to encompass $N_{\mathrm{gal}}\sim 10^3$ star-forming dark matter halos with $z\sim9$ virial masses from $M_{\mathrm{vir}} \sim 10^6\mathrm{-}10^{10}\,\Msun$. The background cosmology is consistent with results from \textit{Planck} \citep{aghanim2020}. Each dark matter particle represents a mass of $m_{\mathrm{DM}} = 4.7 \times 10^3\,\Msun$, while each gas element is $m_{\mathrm{baryon}} = 800\,\Msun$. For full simulation details, see \citet{samuel2026}.

FIRE-3 includes radiative heating and cooling of gas and chemistry for 11 separately-evolved elements (H, He, C, N, O, Ne, Mg, Si, S, Ca, Fe) over a wide temperature range $T = 1\mathrm{-}10^{10}\unit{K}$. Gas kernel sizes are adaptive, shrinking to provide high resolution in high-density regions. Star particles of mass $m_{\mathrm{baryon}} = 800\,\Msun$ form from gas that is self-gravitating, Jeans unstable, and in a converging flow. The local rate of star formation is $\dot{\rho_{\star}} = \epsilon_{\mathrm{ff}}\rho_{\mathrm{gas}}/t_{\mathrm{ff}}$, where $\rho_{\mathrm{gas}}$ is the gas density, $t_{\mathrm{ff}}$ is the free fall time, and we set the star formation efficiency per free fall time to $\epsilon_{\mathrm{ff}}=1$. Many of the improvements in gas cooling and star formation from FIRE-2 to FIRE-3 are relevant for high-redshift, low-metallicity star cluster formation. FIRE-3 implements a more accurate treatment of metal-free gas by explicitly modeling $\mathrm{H}_2$ and $\mathrm{HD}$ cooling. Star formation rates no longer scale with the molecular fraction of gas, which can artificially suppress starbursts in low-metallicity environments where molecule formation is inefficient but atomic or dust cooling are still effective \citep{glover2012,hopkins2023}. Furthermore, star formation no longer requires that gas exceed an arbitrary density threshold $n > 1000\unit{cm}^{-3}$, which introduces an artificial scale and resolution dependence that can influence, for example, the sizes and densities of star clusters \citep{hopkins2013,grudic2019,grudic2018}. The simulation used in this work uses FIRE-3 prescriptions; a detailed comparison of star cluster populations formed in FIRE-2 and FIRE-3 simulations is beyond the scope of this work \citep[for FIRE-2 studies of star clusters, see][]{kim2018,ma2020,ma2021,grudic2023}.

Each $800 \,\Msun$ star particle represents a simple stellar population with mass and metal abundances inherited from its parent gas element. Stellar feedback is the average contribution of a \citet{kroupa2001} initial mass function, varying as a function of star particle age, mass, and iron abundance [Fe/H]. Implemented feedback processes include Type II and Ia supernovae (with updated nucleosynthetic yields), continuous stellar mass loss and momentum transfer from OB and AGB stellar winds, photoionization and photoelectric heating, and radiation pressure. Feedback ejects mass, metals, and momentum into neighboring gas elements while maintaining energy and momentum conservation. In young star clusters, stellar feedback can expel gas from the central regions, halting star formation and reducing the depth of the local gravitational potential. Feedback is not directly coupled to neighboring star particles.

The simulation implements a simple model for the evolution of extremely metal-poor (Population III, or Pop III) stars, as described in \citet{gandhi2026} and \citet{samuel2026}. A Population III star particle is defined as any star particle with a total metal content of $Z < 10^{-5}\,Z_{\odot}$. These particles have boosted feedback and mass-loss rates until the stellar mass is exhausted, which occurs roughly $4$ Myr after formation, on average. However, the model does not include theoretical Pop III-specific physical properties, such as pair-instability supernovae. Population III star particles may form in clusters and are treated in the same way as all other star particles by our cluster-finding algorithm. However, the high mass-loss rates of Pop III stars imply that any potential star clusters dominated by Pop III stars are likely to evaporate soon after formation.

Besides the simple Pop III model, the simulation does not include any additional physics beyond the default FIRE-3 prescriptions. Smaller-scale, higher-resolution simulations indicate that some omitted physical processes may influence star cluster properties, such as close stellar encounters \citep[][]{lahen2025}, magnetic fields \citep{kim2021}, and black hole formation and growth from stellar collisions \citep[e.g.,][]{rantala2026b,vergara2026}. The combined effects of these physical processes is unclear, so we do not attempt to apply any corrections to our star cluster properties.

Star clusters emerge from massive gas clouds that form many $800\,\Msun$ star particles in close proximity. The simulation does not contain cluster sink particles \citep[e.g.,][]{li2017a} nor any analytic determination of cluster properties given the properties of its natal gas cloud \citep[e.g.,][]{grudic2023}. Thus, the simulation mass and spatial resolution limit the accuracy and measurable precision of star cluster properties. Clusters with masses approaching the baryonic mass resolution $m_{\mathrm{baryon}} = 800\,\Msun$ will suffer uncertainties in their measured masses and kinematics \citep[e.g.,][]{trenti2010}. We will generally consider a lower limit of $50$ star particles ($M_{\star} \approx 4 \times 10^4\,\Msun$, see Section \ref{sec:cluster_identification_and_tracking}) when cataloging star clusters. The density of star clusters is jointly limited by the minimum gas kernel size $h_{\mathrm{gas}}^{\mathrm{min}}=0.1\unit{pc}$ and the baryonic softening length $\varepsilon_{\star}=2\unit{pc}$. When a simulated star cluster forms from its natal gas, the interparticle separation can be as small as $h_{\mathrm{gas}}^{\mathrm{min}}$, implying a maximum stellar surface density of $\Sigma_{\star,\mathrm{max}} \sim m_{\mathrm{baryon}}/(h_{\mathrm{gas}}^{\mathrm{min}})^2 = 8 \times 10^4\,\Msun\unit{pc}^{-2}$. However, because star particle interactions are softened on scales of $\sim \varepsilon_{\star}$, simulated clusters with radii $R_{\mathrm{cl}} \sim \varepsilon_{\star}$ have unresolved internal structures, and their radii and densities should be considered upper and lower limits, respectively. We find that the effects of baryonic softening are especially pronounced for clusters resolved by a low number of particles, but the effects are mitigated when $N_{\mathrm{cl}} \gtrsim 50$.

By $z=8.9$, the CampFIRE-800 volume contains a cosmological sample of $N_{\mathrm{gal}} = 474$ galaxies with stellar masses spanning $M_{\star} = 10^5$ to $1.2 \times 10^8\,\Msun$ (see Figure \ref{fig:smhm-z9} for more details). Figure \ref{fig:zoomzoomzoom} showcases the range of physical scales in the simulation with a Mpc-size dark matter projection (left panel), galaxy-size stellar projection (center panel), and cluster-size star particle scatterplot projections (right panels), zooming in from left to right. Galaxies populate dark matter halos along large-scale filamentary structures, and each $M_{\star}>10^5\,\Msun$ galaxy is massive enough to host multiple star clusters with $N_{\mathrm{cl}} \geq 50$. The exemplified galaxy in the center panel is the most massive galaxy in the simulated volume at $z=8.9$ ($M_{\star} = 1.2 \times 10^8\,\Msun$), featuring over 100 individual star clusters, each resolved with dozens to thousands of star particles. The right panels highlight three star clusters of varying mass ($M_{\mathrm{cl}} = 1.5 \times 10^4$ to $7.0 \times 10^5\,\Msun$) and age ($0.3$ to $340\unit{Myr}$) located within the galaxy in the center panel, showing individual star particles as points colored by cluster membership. In each panel, white points are particles assigned to the cluster by our cluster-finding algorithm (see Section \ref{sec:cluster_identification_and_tracking}) and blue particles are other particles in the vicinity. 

Dark matter, gas, and star particle data are saved every $\Delta t = 15\,\mathrm{Myr}$ from $z\approx30$ to $z\approx9$, providing 30 evenly-spaced snapshots of galaxy formation and evolution throughout cosmic dawn. Dark matter halo catalogs and merger trees are post-produced using ROCKSTAR and CONSISTENT-TREES \citep{behroozi2012,behroozi2012a}. In this work, we will use the star particle data to generate catalogs of star clusters and the dark matter halo catalogs to associate clusters with their host galaxies.

\section{Cluster Identification and Tracking}
\label{sec:cluster_identification_and_tracking}

\subsection{Cluster Identification}
\label{sec:cluster_identification_and_tracking:cluster_identification}

\begin{figure*}
    \centering
    \includegraphics[width=\textwidth]{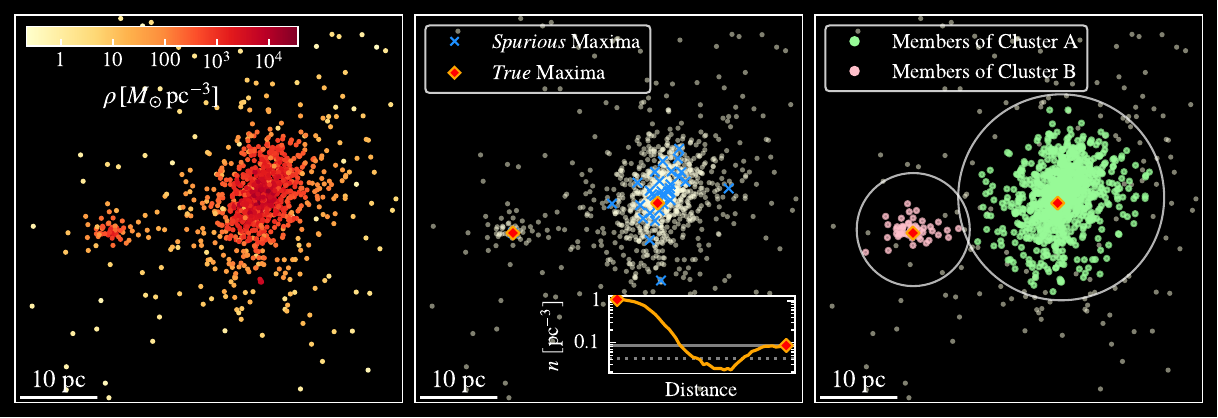}
    \caption{Visual representation of our cluster-finding algorithm, \texttt{KingsDominion}. Step 1 (\textit{left}): Estimate the density at each particle position. Step 2 (\textit{center}): Identify local maxima in stellar density on star cluster scales. For efficiency, a $k$-d tree is first queried for all particles that are denser than their ten nearest neighbors (blue crosses), many of which are ``spurious'' maxima. The maxima are then filtered to particles that are densest among all neighbors within $10\,\mathrm{pc}$, the typical scale of star clusters (``true'' maxima, red diamonds). For purity, we test all pairs of peaks within $100\,\mathrm{pc}$ of one another (inset panel) to ensure a sufficient dip in density (dotted line). Step 3 (\textit{right}): Form particle groups. True maxima serve as seeds: nearby particles are assigned to each maximum down to a preset minimum density. For adjacent clusters, the algorithm imposes a maximum radius to avoid overlap. For the example shown, member particles are colored pink and green, and full-mass radii are marked with open white circles.}
    \label{fig:algorithm-schematic}
\end{figure*}

To identify star clusters in CampFIRE-800, we develop a new cluster-finding algorithm, \texttt{KingsDominion}, that analyzes star particle positions at each simulation snapshot. \texttt{KingsDominion} employs methods from \texttt{Phinder} \citep{grudic2018a} and \texttt{CloudPhinder} \citep{guszejnov2020} for its initial steps, but adds refinement steps to ensure the purity of the cluster catalogs. Essentially, \texttt{KingsDominion} is a two-step process: find local maxima in stellar density on the scale of star clusters, and assign nearby particles to each peak. We describe each step of the algorithm below and visualize the process in Figure \ref{fig:algorithm-schematic}:
\begin{enumerate}
    \item[1.] \textit{Estimate the local stellar density at each star particle position.} For this task, we use the \texttt{Meshoid}\footnote{Code available at https://github.com/mikegrudic/meshoid} python package, an efficient algorithm that considers the nearest $N_{\mathrm{ngb}}=32$ neighboring particles in computing the density at the queried locations. We find that cluster catalogs are not sensitive to an increase in $N_{\mathrm{ngb}}$. This step prepares a search for dense associations of star particles throughout the simulated volume (Fig. \ref{fig:algorithm-schematic}, left panel).
    
    \item[2a.] \textit{Find particles located at local density maxima.} The algorithm uses the locations of density maxima within star clusters to serve as central reference points for associating member particles in the subsequent step. To find these density peaks efficiently, we construct a $k$-d tree \citep{bentley1975} from star particle positions using the standard implementation in SciPy \citep{virtanen2020}. Ultimately, the algorithm queries the $k$-d tree to compile a list of star particles that are denser than any neighboring particle within the typical radius of a star cluster, which we set as $10\unit{pc}$. Querying $\sim 10^7$ particles for their neighbors within $10\unit{pc}$ is extremely slow (many particles have $>10^3$ neighbors within $10\unit{pc}$), so we split the computation into two efficient steps. First, we query the 10 nearest neighbors of each particle (out to a maximum of $10\unit{pc}$), saving only particles that are denser than all of the others. This step is very efficient, even for $\sim 10^7$ particles, but it flags many ``spurious'' maxima due to slight fluctuations in the density field on sub-parsec scales (Fig. \ref{fig:algorithm-schematic}, center panel, blue crosses). From this polluted list of maxima, we construct a second $k$-d tree and query for the desired result: particles denser than any neighbor within $10\unit{pc}$ (red diamonds). The second query is similarly efficient because the number of points in the tree is small compared to the first tree.
    
    \item[2b.] \textit{Reduce multi-peak star-forming complexes.} Before we use the list of maxima from step (2a) to build particle groups, we implement a refinement step to handle the specific case of spatially-extended ($R \sim 10\mathrm{-}100\unit{pc}$) star-forming complexes. Using a new $k$-d tree, we examine all adjacent pairs of maxima that are separated by less than $100\,\mathrm{pc}$. For each pair of maxima, we sample the stellar number density of star particles $n_{\star}$ along the line segment that connects the two (Fig. \ref{fig:algorithm-schematic}, center panel inset). If $n_{\star}$ dips below $0.5\times n_2$, where $n_2$ is the density at the lesser peak, both maxima are considered to represent distinct, adjacent clusters. Otherwise, it is likely that multiple peaks were inaccurately assigned to the same extended stellar complex, and the lesser peak is removed from the list of maxima. For adjacent clusters, the distance $r_{\mathrm{dip}}$ to the number density minimum is stored to serve as a maximum radius in the following step. At the $z=8.9$ snapshot, this refinement step removes $41\%$ of the maxima identified in (2a). In Figure \ref{fig:algorithm-schematic}, the two clusters shown are separated by less than $100\unit{pc}$, but they are considered distinct because $n_{\star}$ dips below $0.5 \times n_2$ in the intermediate space (center panel inset, dotted line).
    
    \item[3.] \textit{Build particle groups around flagged maxima.} We assume that the particles flagged in steps (2a) and (2b) correspond, roughly, to the centers of star clusters. In increasing order of distance from each density peak, surrounding particles are associated with the peak until either (1) the ambient stellar density drops below $\rho_{\mathrm{FoF}} = m_{\mathrm{baryon}}/l_{\mathrm{FoF}}^3 \sim 1\,\Msun\unit{pc}^{-3}$, where $l_{\mathrm{FoF}}=8\unit{pc}$ is the friends-of-friends (FoF) linking length, or (2) the particle is farther from the peak than $r_{\mathrm{dip}}$, as defined in step (2b). The result is a list of particle groups corresponding to star clusters. Across all snapshots, we identify 23103 clusters, some of which are direct descendants of clusters in previous snapshots (see Section \ref{sec:cluster_tracking}).

    \item[4.] \textit{Flag poorly-resolved or unbound clusters.} As we discuss further in Section \ref{sec:cluster_identification_and_tracking:cluster_properties}, we restrict our analysis in this work to the subset of clusters that are well-resolved and gravitationally bound. Our selection criteria amount to a lower limit on the number of member particles ($N_{\mathrm{cl}} \geq 50$) and an upper limit on the cluster virial parameter ($\alpha_{\mathrm{vir}} < 1$; see Eq. \ref{eq:virial_parameter} and associated discussion). These cuts reduce the total number of analyzed clusters from 23103 to 11102 ($\sim52\%$ excluded). This number is far greater than the number of \textit{independent} clusters; as we compute later in Section \ref{sec:cluster_tracking}, we identify only 1488 independent branches of cluster evolution. 
\end{enumerate}

We run the \texttt{KingsDominion} algorithm to generate cluster catalogs for every snapshot in the CampFIRE-800 simulation ($9 \lesssim z \lesssim 20$). These catalogs depend only on star particle positions, identifying all dense associations of stars regardless of kinematics, ages, metallicities, dark matter, or gas content.

\subsection{Definitions of Cluster Properties}
\label{sec:cluster_identification_and_tracking:cluster_properties}

Each star cluster in our catalogs is defined by a list of star particle indices. These indices point to entries in particle catalogs, from which we retrieve particle positions, masses, kinematics, and ages, and subsequently estimate cluster properties.

We assess the resolution of a cluster using the number of member particles $N_{\mathrm{cl}}$ associated with it. For this study, we define \textit{well-resolved} clusters as clusters with $N_{\mathrm{cl}} \geq 50$. Excluding clusters with fewer particles mitigates numerical errors in measurements of, e.g., mass and kinematics. Of the 23103 clusters identified in steps 1--3 above, 11809 ($\sim 51\%$) have $N_{\mathrm{cl}} < 50$.

The mass of a cluster is $M_{\mathrm{cl}} = \sum_i m_i$, where $m_i \approx m_{\mathrm{baryon}}$ are the individual star particle masses (which decrease slowly over time due to stellar feedback). The $N_{\mathrm{cl}} \geq 50$ resolution cut translates to a lower cluster mass limit of $M_{\mathrm{cl}} \gtrsim 4 \times 10^4\,\Msun$. Local-Universe observations and higher-resolution simulations indicate that clusters do form with masses lower than this limit, so our mass functions will be artificially truncated \citep[for higher-resolution simulations, see, e.g.,][]{brown2021,andersson2024,lahen2025}. Additionally, galaxy-scale cluster mass fractions may be considered lower limits, because stellar mass that forms in low-mass clusters will not be included.

We define the size of a cluster by the half-mass radius $R_{\mathrm{cl},50}$, the radius at which $50\%$ of the cluster mass is enclosed. Then, we can define the half-mass surface density as $\Sigma_{\mathrm{cl},50} = M_{\mathrm{cl}} / (2 \pi R_{\mathrm{cl},50}^2)$ and the half-mass density as $\rho_{c,50} = 3M_{\mathrm{cl}}/(8\pi R_{\mathrm{cl},50}^3)$. We compute analogous quantities using the cluster $90\%$- and $100\%$-mass radii (e.g., for virial parameter calculations), but, unless otherwise stated, the default cluster radius is the half-mass radius $R_{\mathrm{cl},50}$. We note that our reported surface density values assume that clusters are spherically symmetric; for non-spherical clusters, the surface density changes as a function of observer orientation. 

We determine cluster kinematics from the particle velocity vectors $\vec{v}_i = (v_x,v_y,v_z)$. For this study, the relevant kinematic quantity is the velocity dispersion $\sigma_{\mathrm{cl}}^2 = \sigma_{v,x}^2 + \sigma_{v,y}^2 + \sigma_{v,z}^2$, where $\sigma_{v,x}$ is the standard deviation of $x$-axis velocity values. From the cluster velocity dispersion, mass, and size, we compute the cluster virial parameter as a measure of gravitational self-boundedness,
\begin{equation}
\label{eq:virial_parameter}
    \alpha_{\mathrm{vir}} = \frac{5\sigma_{\rm{1D}}^2R_{\mathrm{cl},90}}{GM_{\mathrm{cl},90}},
\end{equation}
where $\sigma_{\mathrm{1D}} = \sigma_{\mathrm{cl}}/\sqrt{3}$ is the one-dimensional velocity dispersion, $R_{\mathrm{cl},90}$ is the radius enclosing $90\%$ of the cluster mass, and $M_{\mathrm{cl},90} = 0.9M_{\mathrm{cl}}$. We restrict all subsequent analysis to \textit{gravitationally bound} clusters with $\alpha_{\mathrm{vir}} < 1$. This cut removes transient or expanding associations of star particles and retains those with low velocity dispersions relative to the stellar gravitational potential well. Of the 11809 clusters identified with $N_{\rm cl} \geq 50$, only 192 ($\sim 2\%$) have $\alpha_{\mathrm{vir}}>1$, and $74\%$ of these are lower mass with $M_{\rm cl} < 10^5\,\Msun$. So, our sample of clusters is only slightly reduced by the boundedness criterion.

Each cluster member particle has an associated formation time $t_i$ with precision comparable to the local timesteps ($\Delta t \ll \mathrm{Myr}$ in dense gas). We define the cluster formation time $t_{\mathrm{cl}}$ as the mean particle formation time and the cluster age as $t - t_{\mathrm{cl}}$, where $t$ is the cosmic time at observation. Further, we define the cluster age spread $\sigma_{\mathrm{age}}$ as the range containing 95\% of the distribution of member particle ages (symmetric about the median age).

Dark matter halo catalogs include lists of star particles that are associated with each halo for galaxy-scale analysis. As described in \citet{samuel2026}, star particles are assigned to halos in decreasing order of halo mass. Star particles in the vicinity of a dark matter halo must be within $0.5 R_{\rm 200m}$ to be assigned, where $R_{\rm 200m}$ is the radius at which the halo density is 200 times the cosmic mean density. We associate clusters with dark matter halos by cross-matching particle indices in cluster and halo catalogs; a cluster is associated with the same halo as its member particles. For all clusters associated with a host halo/galaxy, we store a number of boolean flags. We consider a cluster to be \textit{galactocentric} if it contains the center of mass of its host galaxy within its full-mass radius, $R_{\mathrm{cl},100}$. Similarly, a cluster is \textit{halocentric} if it encompasses the host halo center of mass. A cluster is \textit{isolated} if it has no companion clusters associated with the same host halo, and it is \textit{mass-dominant} if it makes up more than half of the host galaxy stellar mass (i.e., $M_{\mathrm{cl}}/M_{\star} > 0.5$).

\subsection{Cluster Tracking}
\label{sec:cluster_tracking}

The simulation tags all star particles, including cluster member particles, with a unique identification number that remains constant across snapshots, allowing us to track them over time. We take advantage of this feature to link progenitor and descendant clusters between snapshots. We generate a cluster merger tree file, similar to the CONSISTENT-TREES halo merger tree \citep{behroozi2012a}. We compile all information from each cluster catalog into one list, and a simple algorithm searches for progenitors and descendants of each cluster by cross-matching particle IDs.
\begin{itemize}
    \item The \textit{descendants} of cluster $A$ are the clusters identified in the subsequent snapshot that contain any star particles associated with $A$. The \textit{main descendant} is the descendant with the most stellar mass in common.
    \item Similarly, the \textit{progenitors} of cluster $A$ are clusters identified in the previous snapshot that contain any star particles associated with $A$. The \textit{main progenitor} is the progenitor that contributes the most stellar mass.
\end{itemize}
In the vast majority of cases, a cluster has one progenitor (or zero, if it just recently formed) and one descendant (or zero, if it subsequently disrupts). However, cluster mergers do occur in the simulation, especially in nuclear clusters at the centers of massive galaxies, so some clusters have multiple progenitors. Cluster splitting among multiple descendants is rare, but can occur, e.g., during merger events.

Cluster \textit{disruption} occurs when a cluster either (1) has no descendant cluster in the subsequent snapshot (dissolution), or (2) has a descendant, but is a minority contributor to the descendant (merging). If a cluster merges with a less-massive cluster, it is not considered disrupted yet. If a cluster expands to a virial parameter of $\alpha_{\mathrm{vir}} > 1$ or declines in particle number to $N_{\mathrm{cl}} < 50$, it is flagged as unbound or poorly-resolved, but it is not considered disrupted until the occurrence of one of the two events above. Essentially, disruption occurs when cluster particles are not primarily responsible for a peak in stellar density in the subsequent snapshot. We define the \textit{survival time} of a cluster as the time between the snapshots of first and last identification. As mentioned in Section \ref{sec:simulations}, our mass resolution, baryonic softening, and lack of relevant physical processes such as magnetic fields and black holes limit the accuracy of survival times in our simulated clusters.

Using progenitor--descendant pairs, we trace full evolutionary branches of clusters across all cluster catalogs. Of the 11102 well-resolved and gravitationally-bound clusters identified across all snapshots between $9 \lesssim z \lesssim 20$, 9614 ($\sim 87\%$) are evolved counterparts of clusters in previous snapshots; there are only 1488 distinct, independent branches. This implies that well-resolved, bound clusters are tracked for $7\mathrm{-}8$ snapshots, or approximately $105\mathrm{-}120\unit{Myr}$, on average. The last entry in each branch either corresponds to the snapshot before disruption (21\%) or the last snapshot in the simulation (79\%).

\subsection{Cluster-like Dwarfs and Nuclear Clusters}
\label{sec:cluster_identification_and_tracking:cluster_like_dwarfs_and_nuclear_clusters}

\begin{figure*}
    \centering
    \includegraphics[width=\textwidth]{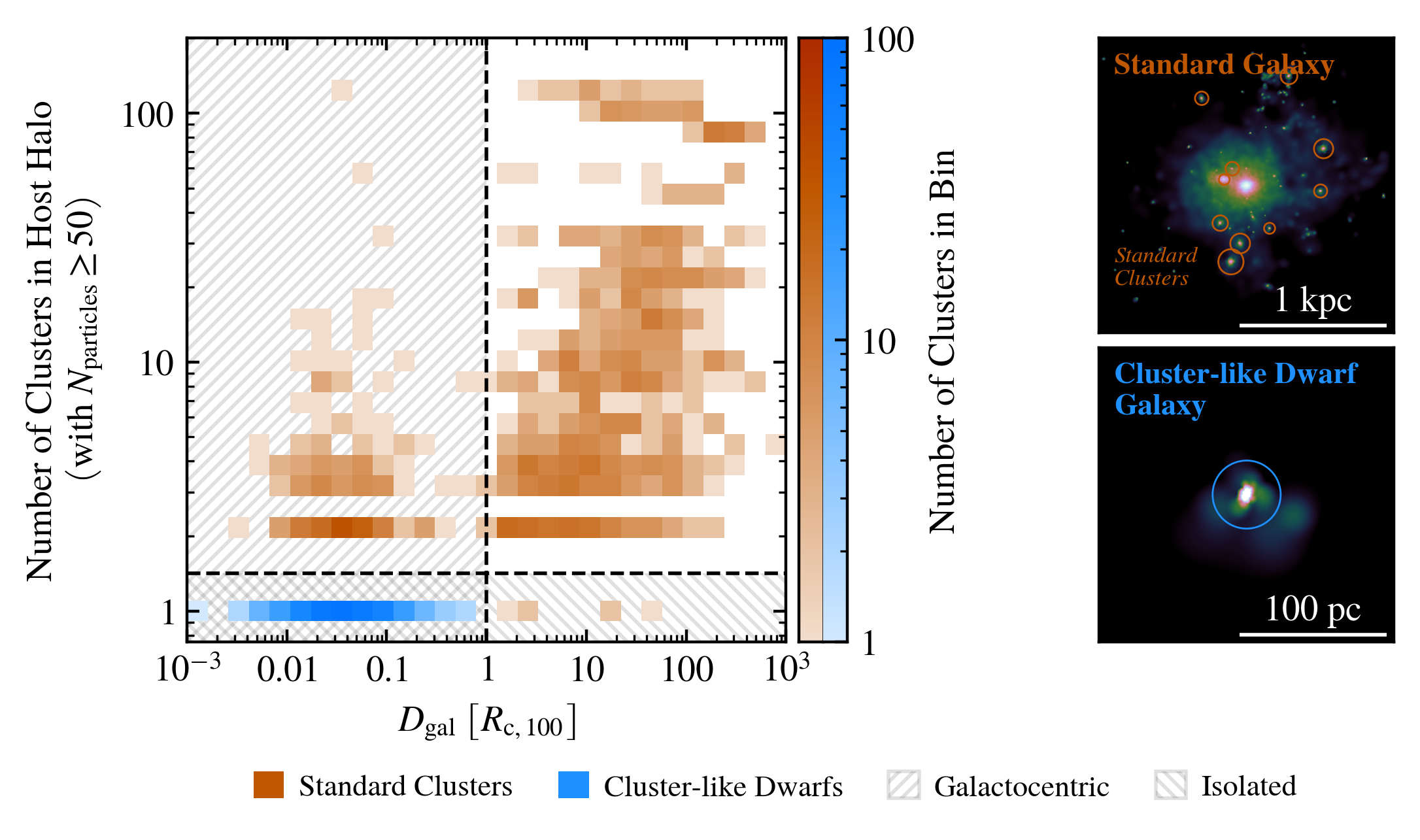}
    \caption{\textit{Left}: The definition of \textit{cluster-like dwarfs} (blue) as distinct from \textit{standard clusters} (orange). Cluster-like dwarfs are star clusters that are galactocentric and isolated. A cluster is galactocentric if the galaxy center lies within the cluster, i.e., the distance between galaxy center and cluster center is $D_{\mathrm{gal}} < R_{\mathrm{c,100}}$, where $R_{\mathrm{c,100}}$ is the cluster full-mass radius (positive-slope hatches). A cluster is isolated if it is the only $N_{\mathrm{cl}} \geq 50$ cluster associated with its host dark matter halo (negative-slope hatches). Cluster-like dwarfs occupy the lower-left quadrant of the plot. \textit{Right}: Two galaxies chosen to exemplify each cluster classification. The high-mass standard galaxy (upper panel) has many standard star clusters (circled) around the central nuclear cluster. The compact cluster-like dwarf (lower panel) has no stellar structure in its host halo besides the cluster. The example galaxies correspond with the boxed points in Figure \ref{fig:smhm-z9}.}
    \label{fig:cld-definition}
\end{figure*}

The cluster-finding algorithm identifies all dense associations of star particles that are well-resolved ($N_{\mathrm{cl}} \geq 50$) and gravitationally bound ($\alpha_{\mathrm{vir}} < 1$), regardless of other cluster properties or environment. Now, we use cluster properties computed in Section \ref{sec:cluster_identification_and_tracking:cluster_properties} to flag two subpopulations of particular interest.

First, we observe in our catalogs a population of compact dwarf galaxies with densities and age dispersions consistent with typical star clusters in the simulation (see Section \ref{sec:cluster-properties} and \citealt{samuel2026}). We term these hybrid stellar structures \textit{cluster-like dwarfs} (CLDs) and flag them in our catalogs as clusters that are (1) associated with a dark matter halo, (2) coincident with the center of mass of their host halo stellar mass (galactocentric), and (3) the only $N_{\mathrm{cl}} \geq 50$ cluster in their host halo (isolated). Figure \ref{fig:cld-definition} demonstrates this definition by plotting the galactocentric distance $D_{\mathrm{gal}}$ (in units of the cluster full-mass radius $R_{\mathrm{cl,100}}$) against the number of $N_{\mathrm{cl}} \geq 50$ clusters in the host halo for every independent cluster in the simulation (at formation). Of the 1488 independent clusters identified throughout the simulation, 613 ($41\%$) are flagged as galactocentric at formation ($D_{\mathrm{gal}} < R_{\mathrm{cl,100}}$), 404 ($27\%$) are isolated, and 393 ($26\%$) are both galactocentric and isolated (i.e., cluster-like dwarfs). 

The right-hand panels of Figure \ref{fig:cld-definition} show stellar projections of two galaxies chosen to exemplify the two cluster classifications. Clusters identified by our cluster-finding algorithm are circled in both panels. The clusters in the upper panel are classified as standard; they are neither galactocentric nor isolated because they are offset from the galaxy center and exist in the same host halo as many other clusters. They therefore lie in the upper-right quadrant of the left-hand heatmap. A cluster-like dwarf is circled in the lower-right panel; it is both galactocentric and isolated, so it lies in the lower-left quadrant of the heatmap. In our analysis, we use the term ``cluster-like dwarf'' to refer to galaxies (in our halo catalogs) that host CLD-flagged star clusters as well as the star clusters (in our cluster catalogs) themselves. Often times, the difference between these definitions is negligible, amounting to a few particles in the host halo that are distant enough from the central cluster to be missed by step (3) in Section \ref{sec:cluster_identification_and_tracking:cluster_identification}.

Second, our algorithm identifies a small number of star clusters hosting multi-modal or continuous star formation at the nucleus of their host galaxies. We define \textit{nuclear clusters} (NCs) as star clusters that (1) are associated with a dark matter halo, (2) are galactocentric, and (3) have high age spreads of $\sigma_{\mathrm{age}} > 15\unit{Myr}$, well above the typical age spreads of single-burst clusters in the simulation, including cluster-like dwarfs ($\sigma_{\mathrm{age}} \lesssim 5\unit{Myr}$, see Section \ref{sec:cluster-properties:formation-and-survival-times}). Of the 1488 independent clusters identified throughout the simulation, only 11 ($0.7\%$) become nuclear clusters at any time in their evolution. We do not claim that these objects are analogs or progenitors of nuclear clusters observed in the local Universe \citep[][]{neumayer2020}. Rather, these objects are similar to galactic bulges: extended, dense stellar associations that contain continuous or multi-modal star formation histories, possibly fed by accreted star clusters. In subsequent analysis, we omit star formation in NCs from galaxy-scale cluster formation efficiencies and mass fractions. The central cluster visible in the upper-right panel of Figure \ref{fig:cld-definition} is classified as a nuclear cluster.

We will refer to all clusters that are not cluster-like dwarfs or nuclear clusters as \textit{standard clusters}. Furthermore, we refer to galaxies that are not cluster-like dwarfs as \textit{standard galaxies}. Standard clusters or galaxies do not necessarily adhere to any standard values for measured quantities; the term is a neutral placeholder chosen to represent the complement of the population of cluster-like dwarfs.

\section{Cluster Properties}
\label{sec:cluster-properties}

In this Section, we report on select physical properties of the identified star clusters for comparison with high-redshift and local-Universe observations. In Section \ref{sec:cluster-properties:masses}, we present the cluster mass function and compare it with expectations from observations and theory. In Section \ref{sec:cluster-properties:formation-and-survival-times}, we provide a timeline of cosmic cluster formation and survival from the first stars to the end of the simulation at $z \sim 9$. In Section \ref{sec:cluster-properties-multiplicity}, we compute cluster multiplicity in our simulated galaxies. Finally, in Section \ref{sec:cluster-properties:sizes-and-densities}, we compare the distribution of cluster sizes and densities to observed high-redshift clusters and local globular clusters.

\subsection{Masses}
\label{sec:cluster-properties:masses}

\begin{figure*}
    \centering
    \includegraphics[width=\textwidth]{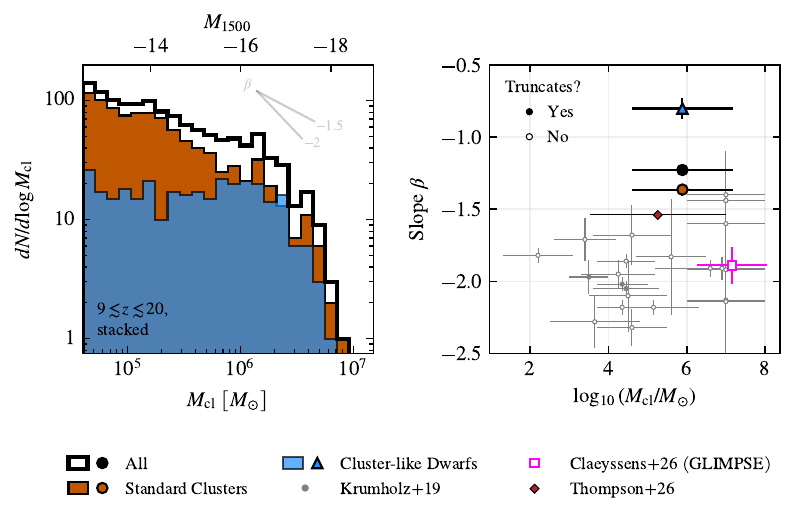}
    \caption{\textit{Left}: Initial cluster mass function (ICMF) $\dd N/\dd\log M$ in CampFIRE-800 (black), divided into a standard cluster mass function (orange) and CLD mass function (blue). The mass functions include clusters from all simulation snapshots ($9 \lesssim z \lesssim 20$). The upper axis provides a conversion from cluster mass to absolute magnitude at 1500\,\AA\ from \citet{boylan-kolchin2017}, assuming a simple stellar population with an age of 5 Myr. The ICMF follows a truncated power law with a shallow slope of $\beta = -1.23 \pm 0.04$ and truncation mass $M_{\mathrm{crit}} = 3.01^{+0.45}_{-0.37} \times 10^6\,\Msun$. Massive $M_{\mathrm{cl}} > 10^6\,\Msun$ clusters account for $62\%$ of global cluster mass ($72\%$ of global CLD mass, $59\%$ of global standard cluster mass). \textit{Right}: Mass function slopes $\beta$ derived from Schechter function fits of the simulated cluster mass functions (large black, orange, and blue symbols) compared with slopes measured from local observations \citep[small black circles,][]{krumholz2019}, the GLIMPSE survey \citep[$60$ clusters, $0.5 < z < 8.2$, pink square,][]{claeyssens2026b}, and the \texttt{HiRes} simulation in \citet{thompson2026}. Horizontal errorbars indicate the range in cluster mass over which the measurement was made. Symbol fill state indicates whether a truncation is statistically preferred in each study.}
    \label{fig:cmf}
\end{figure*}

\begin{table}
    \centering
    \begin{tabular}{|l|r|r|r|}
        \hline
        Fit Parameter & \textbf{All} & Standard & CLD \\
        \hline
        $\beta$ & $-1.23^{+0.04}_{-0.04}$ & $-1.36^{+0.04}_{-0.04}$ & $-0.80^{+0.07}_{-0.07}$\\
        $M_{\mathrm{crit}}/10^6\,\Msun$ & $3.01^{+0.45}_{-0.37}$ & $3.35^{+0.75}_{-0.54}$ & $2.02^{+0.38}_{-0.30}$\\
        \hline
        \hline
        $\mathrm{AIC}_{\mathrm{PL}} - \mathrm{AIC}_{\mathrm{SCH}}$ & 88.7 & 43.1 & 66.5\\
        Truncation? & Yes & Yes & Yes\\
        \hline
        \hline
        Sample Size & $1298$ & $973$ & $325$\\
        \hline
    \end{tabular}
\caption{Best-fit Schechter function parameters to the cluster mass functions $\dd N/\dd M$ shown in Figure \ref{fig:cmf}: all clusters, standard clusters, and cluster-like dwarfs. We also provide the difference in Akaike information criterion (AIC) between a Schechter model (SCH) and a pure power law (PL), showing decisive preference for an exponential truncation.}
\label{table:cmf-values}
\end{table}

The most fundamental property of a star cluster is its mass, which is initially correlated with the mass, density, and pressure of its natal gas cloud, and subsequently affected by stellar feedback, environmental interactions, and dynamical relaxation. In high-redshift galaxies, high gas densities and pressures are expected to be conducive to massive cluster formation, but the full shape of the global initial cluster mass function (ICMF) remains unmeasured. In the local Universe, the ICMF $\dd N/\dd M_{\mathrm{cl}}$ has been measured in a wide variety of star-forming environments and is typically well-described by a scale-free power law with slope $\beta \approx -2$ \citep[e.g.,][]{krumholz2019,chandar2026}. Some ICMF measurements and analytical models adopt an exponential truncation at high cluster masses, $\dd N/\dd M_{\mathrm{cl}} \propto M_{\mathrm{cl}}^{\beta}\,e^{-M_{\mathrm{cl}}/M_{\mathrm{crit}}}$ \citep[e.g.,][]{gieles2006,reina-campos2017}. Compilations of cluster surveys suggest that $M_{\mathrm{crit}}$ correlates with the galaxy-scale star formation rate surface density $\Sigma_{\mathrm{SFR}}$, with $M_{\mathrm{crit}} \gtrsim 10^6\,\Msun$ expected for the densities measured in high-$z$ galaxies \citep{adamo2020}. Evolved cluster mass functions, such as globular cluster mass functions, have also been measured and compared with ICMF measurements to constrain cluster mass loss processes \citep[e.g.,][]{kruijssen2026}. 

In our simulation, cluster mass loss over time is likely poorly resolved; in some cases, clusters may lose mass too quickly, and in others, too slowly. As a result, we are best equipped to measure the ICMF rather than an evolved CMF. To achieve this, we combine all cluster catalogs from across the simulation ($9 \lesssim z \lesssim 20$) and filter out all clusters with mean ages $> 15\unit{Myr}$. Furthermore, we filter out actively-forming clusters that have not reached their peak stellar mass by requiring the age spread is less than the mean age ($\sigma_{\mathrm{age}} < \mathrm{age}$). The left-hand panel of Figure \ref{fig:cmf} shows the mass distribution of the remaining young clusters, subdivided into standard clusters and cluster-like dwarfs. In this plot, each histogram value is a raw unnormalized count of clusters per $\log M_{\mathrm{cl}}$ bin, equivalent to $\dd N/\dd \log M_{\mathrm{cl}} = M_{\mathrm{cl}}\,\dd N/\dd M_{\mathrm{cl}}$. The upper axis provides a conversion from cluster mass to absolute magnitude at 1500\,\AA\ from \citet{boylan-kolchin2017}, assuming a simple stellar population with an age of 5 Myr.

We observe clusters and cluster-like dwarfs with initial masses as high as $M_{\mathrm{cl}} \approx 10^7\,\Msun$ ($M_{1500} \approx -18$) and as low as the resolution limit, $M_{\mathrm{cl}} \approx 4 \times 10^4\,\Msun$ ($M_{1500} \approx -13$). The mass functions of standard clusters and cluster-like dwarfs are strikingly different at masses lower than $M_{\mathrm{cl}} \sim 10^6\,\Msun$: the logarithmic abundance of standard clusters per $\log M_{\mathrm{cl}}$ bin increases linearly to the resolution limit, while the abundance of cluster-like dwarfs is roughly constant in $\dd N/\dd \log M_{\mathrm{cl}}$. However, at high masses $M_{\mathrm{cl}} \gtrsim 10^6\,\Msun$, the standard cluster and CLD mass functions converge, with roughly equal number counts per $\log M_{\mathrm{cl}}$ bin between $10^6 \lesssim M_{\mathrm{cl}} \lesssim 10^7\,\Msun$. The abundance of high-mass CLDs is therefore roughly equal to the abundance of high-mass clusters within standard galaxies, hinting at a common underlying physical process. However, low-mass clusters are significantly more abundant than low-mass cluster-like dwarfs.

Table \ref{table:cmf-values} lists the best-fit Schechter function parameters $\{\beta,M_{\mathrm{crit}}\}$ to the initial mass function of standard clusters, CLDs, and the two populations combined. In every case, the power-law slope $\beta$ is significantly shallower than the typically-observed $\beta = -2$. The combined population is best fit with $\beta = -1.23 \pm 0.04$, pulled to shallower values by the population of cluster-like dwarfs with $\beta_{\mathrm{CLD}} = -0.80 \pm 0.07$. Even excluding CLDs, the ICMF of standard clusters is $\beta_{\mathrm{SC}}=-1.36 \pm 0.04$. We compute the Akaike information criterion (AIC) for Schechter models and pure power laws, finding $\Delta\mathrm{AIC} > 40$ in all cases, strongly in favor of an exponential truncation \citep[$\Delta\mathrm{AIC} > 10$ is generally considered decisive evidence;][]{burnham2002}. The best-fit truncation mass is $M_{\mathrm{crit}} = 3.01^{+0.45}_{-0.37} \times 10^6\,\Msun$ for the combined distribution, and we find similar values for both standard and CLD subpopulations.

A shallow, truncated power-law ICMF indicates enhanced formation of clusters with masses $M_{\mathrm{cl}} \sim M_{\mathrm{crit}}$. In our simulation, $M_{\mathrm{cl}} > 10^6\,\Msun$ clusters account for $62\%$ of the global mass in clusters ($72\%$ of the mass in CLDs, $59\%$ of the mass in standard clusters). Star clusters of these masses are rarely found in the local Universe and account only for a small fraction $z \sim 0$ cluster formation. In $z \sim 0$ spiral galaxies, the truncation mass of the ICMF is typically measured at $M_{\mathrm{crit}} \lesssim 10^5\,\Msun$; \citet{larsen2009} predicts that a typical local spiral galaxy only forms an $M_{\mathrm{cl}} > 10^6\,\Msun$ cluster once every $40\mathrm{-}50\unit{Gyr}$. However, as mentioned earlier, ICMF truncation mass $M_{\mathrm{crit}}$ tends to increase with galaxy-scale star formation rate surface density and a significant number of $M_{\mathrm{cl}} > 10^6\,\Msun$ are observed in strongly starbursting galaxies. 

High-redshift galaxies are generally expected to resemble local starbursting dwarfs due to higher densities and pressures, but the precise shape of the high-$z$ global ICMF remains unconstrained from observations. Some existing cosmological simulations predict a shallow ICMF of $\beta \gtrsim -1.5$ in high-redshift galaxies, especially when the star formation efficiency is high \citep[e.g.,][]{garcia2023,thompson2026}. 
Observationally, \citet{vanzella2026} find that resolved $M_{\rm cl} \sim 10^6\,\Msun$ clusters in the $z \sim 10$ Cosmic Gems galaxy are overabundant relative to expectations given the total stellar mass in the galaxy. They conclude that the CMF must be shallow or truncated on the low end at $M_{\rm cl} \sim 10^5\,\Msun$ to maintain $\sum M_{\rm cl} < M_{\star}$. However, the literature is inconclusive: scale-free $\beta \approx -2$ CMFs are found in other similar computational and observational studies of high-redshift galaxies \citep[e.g.,][]{pascale2025,chen2026a,claeyssens2026b}.

The right panel of Figure \ref{fig:cmf} compares the best-fit power-law slope of our simulated clusters with observations and other simulations. The large black, orange, and blue points represent the best-fit slopes to the corresponding mass functions in the left panel. Small gray points are well-resolved local-Universe galaxies taken from a compilation in \citet{krumholz2019}. The pink square represents the best-fit power law to $60$ strongly-lensed $0.5 \lesssim z \lesssim 8.2$ clusters from the GLIMPSE survey and others, compiled in \citet{claeyssens2026b}. The red diamond represents the best-fit Schechter function slope to the ICMF in the \texttt{HiRes} simulation from \citet{thompson2026}, which includes $\sim 10^3$ high-$z$ clusters from a simulated galaxy that reached $M_{\star} \sim 10^{10}\,\Msun$ at $z \sim 6$. Horizontal errorbars on each point indicate the mass range over which the CMF was measured, and filled points indicate that a high-mass truncation was preferred over a pure power law. While the $\beta_{\mathrm{CLD}} > -1$ slope of the cluster-like dwarf mass function is shallower than any comparable measurement by several standard deviations, the standard cluster mass function is consistent with the shallowest slopes from \citet{krumholz2019} and the \citet{thompson2026} simulation.

\subsection{Formation and Survival Times}
\label{sec:cluster-properties:formation-and-survival-times}

\begin{figure*}
    \centering
    \includegraphics[width=\textwidth]{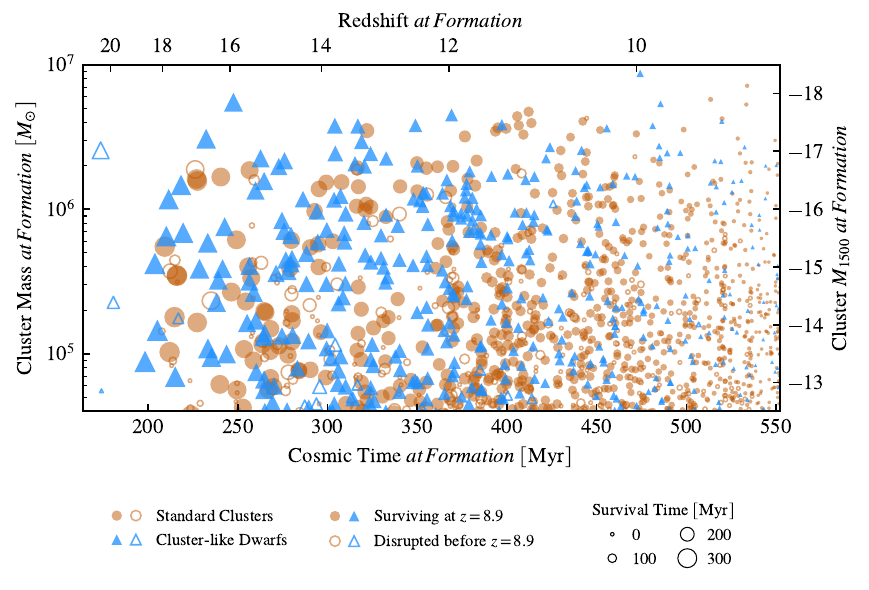}
    \caption{Initial masses and formation times for all well-resolved, bound clusters in CampFIRE-800. Symbol shape and color indicates the cluster classification at birth as either standard (orange) or cluster-like dwarf (blue). Symbol fill state indicates the survival status of the cluster at the end of the simulation, and symbol size indicates the cluster survival time. For clusters surviving at $z=8.9$, the survival time is equal to the cluster age at $z=8.9$. Massive clusters form as early as the first stars ($z\sim 20$) and continue to form abundantly throughout the simulation. Many clusters, even those that form at $z \gtrsim 15$, are long-lived (lifetimes of at least $\sim 300\unit{Myr})$ and survive to the end of the simulation.}
    \label{fig:mass-vs-form-time}
\end{figure*}

JWST has directly resolved massive, bound star clusters as early as $z \sim 10$ and found indirect signatures, such as high star formation rate surface densities and nitrogen enhancement, at even earlier times. In CampFIRE-800, massive cluster formation commences as soon as the first stars form at $z \sim 20$ and continues until the simulation ends at $z=8.9$. Figure \ref{fig:mass-vs-form-time} shows the initial mass of each star cluster analyzed in Section \ref{sec:cluster-properties:masses} ($\sigma_{\mathrm{age}} < \mathrm{age} < 15\unit{Myr}$) plotted against its formation time. The shape and color of each symbol indicate the cluster classification at birth as either standard (orange) or cluster-like dwarf (blue). Clusters with masses up to $M_{\mathrm{cl}} \approx 5 \times 10^6\,\Msun$ ($M_{1500} \approx -18$) have already formed in the simulation by $z = 15$. Many of the earliest well-resolved clusters are isolated cluster-like dwarfs: $40\%$ of clusters formed at $z > 15$ are classified as CLDs, compared to $26\%$ at $15 > z > 8.9$.

The fill state of each symbol indicates whether the cluster survives through (filled) or disrupts before (unfilled) the end of the simulation at $z=8.9$. The symbols are sized by the survival time, which is the time between formation and disruption (defined in Section \ref{sec:cluster_tracking}) for unfilled points and the age of the cluster at $z=8.9$ for filled points. The majority ($79\%$) of well-resolved, bound clusters that form throughout the simulation survive to the simulation end. The remaining $21\%$ of clusters disrupted either by dissolving ($2\%$) or merging with a more massive cluster ($18\%$), with a mean survival time among disrupting clusters of $40\unit{Myr}$. Very few $M_{\rm cl}>4\times 10^4\,M_{\odot}$ clusters dissolve (physically or numerically) over the course of the CampFIRE-800 simulation. Clusters forming as early as $z \sim 18$ survive to the simulation end, including both standard clusters and cluster-like dwarfs. This translates to a maximum age of $\sim 350\unit{Myr}$ at $z=8.9$.

The formation of each star cluster is temporally resolved by the numerical solver, which requires very short time steps of $\sim 10^{-3}\mathrm{-}10^{-1}\unit{Myr}$ in dense regions. Even though the simulation only outputs snapshots every $15\unit{Myr}$, each star particle is tagged with a precise formation time from which we can compute cluster age spreads, $\sigma_{\mathrm{age}}$. All well-resolved, bound clusters have age spreads consistent with single, brief starbursts: the median age spread in clusters across all redshifts is $\sigma_{\mathrm{age}} = 1.8\unit{Myr}$, with a $95\%$ confidence interval of $\sigma_{\age} = (0.5,3.6)\unit{Myr}$. For massive clusters with $M_{\mathrm{cl}} > 10^6\,\Msun$, the median age spread is $\sigma_{\mathrm{age}} = 2.5\unit{Myr}$, corresponding to an average cluster-scale star formation rate of $\mathrm{SFR} \sim 1\,\Msun\unit{yr}^{-1}$. These age spreads are consistent with observations of young massive clusters in nearby galaxies and cosmological simulations with high cloud-scale star formation efficiency per free fall time \citep{parmentier2014,li2018}.

\begin{figure}
    \centering
    \includegraphics[width=\columnwidth]{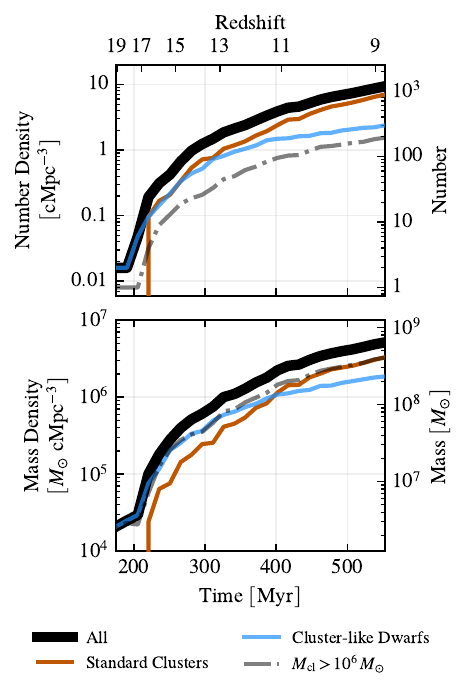}
    \caption{Number density (\textit{top}) and mass density (\textit{bottom}) of well-resolved ($N_{\mathrm{cl}} \geq 50$, $M_{\mathrm{cl}} \gtrsim 4 \times 10^4\,\Msun$), bound ($\alpha_{\mathrm{vir}} < 1$) star clusters over time in the CampFIRE-800 simulation. The total densities (black) are accompanied by densities in three cluster subpopulations (see Section \ref{sec:cluster_identification_and_tracking:cluster_like_dwarfs_and_nuclear_clusters}): standard clusters (orange), cluster-like dwarfs (blue), and massive $M_{\mathrm{cl}} > 10^6\,\Msun$ clusters (gray dashed). The right-hand axes are scaled by the simulation volume ($125\unit{cMpc}^3$) to show the total number and mass of clusters. While low-mass clusters dominate the number density at all redshifts, high-mass clusters dominate the mass density, particularly at the earliest epochs.}
    \label{fig:number-densities}
\end{figure}

The upper panel of Figure \ref{fig:number-densities} shows the number density of clusters at each snapshot over the course of the simulation. The number of clusters in the simulated volume steadily increases over time from $n \sim 0.1\unit{cMpc}^{-3}$ at $z \sim 17$ to $n \sim 10\unit{cMpc}^{-3}$ at $z \sim 9$, implying that the rate of cluster formation consistently exceeds the rate of cluster disruption. Subdividing the total number density into cluster subtypes, we see that the number of standard clusters is comparable to the number of cluster-like dwarfs at $z \gtrsim 13$, but standard clusters exceed CLDs in number at $z \lesssim 13$. In global \textit{mass} density (lower panel), CLDs dominate standard clusters up to $z \sim 11$ because CLDs are more massive than standard clusters, on average (see Section \ref{sec:cluster-properties:masses}).

In both panels of Figure \ref{fig:number-densities}, we distinguish a subset of star clusters with very high masses of $M_{\mathrm{cl}} > 10^6\,\Msun$ (gray lines). These clusters consistently make up $\sim 15\mathrm{-}25\%$ of the total $M_{\mathrm{cl}} \gtrsim 4 \times 10^4\,\Msun$ cluster population by number, but $55\mathrm{-}75\%$ of the total mass. At $z \sim 9$, $M_{\mathrm{cl}} > 10^6\,\Msun$ clusters are abundant at $n \sim 1\unit{cMpc}^{-3}$, and their abundance is increasing with time. As mentioned in Section \ref{sec:cluster-properties:masses}, our simulation predicts that massive clusters account for a much higher fraction of global cluster mass than measured in the local Universe.

\subsection{Multiplicity}
\label{sec:cluster-properties-multiplicity}

\begin{figure*}
    \centering
    \includegraphics[width=\textwidth]{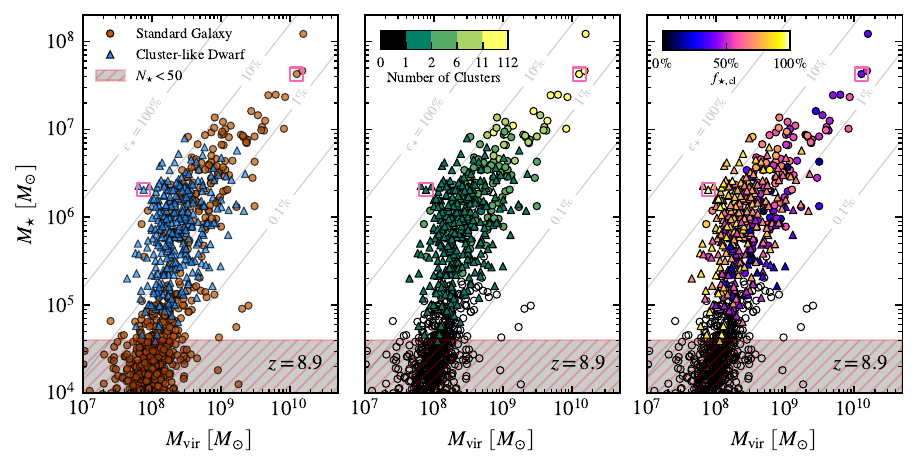}
    \caption{Stellar mass--halo mass relation for CampFIRE-800 galaxies at $z=8.9$. Diagonal lines indicate fixed values of halo-scale star formation efficiency $\epsilon_{\star} = M_{\star}/(f_b M_{\mathrm{vir}})$. The red hatched regions approximately mark $N_{\star} < 50$ star particles, which is fewer than the particle number minimum for a single well-resolved cluster. \textit{Left}: Each symbol is colored by its classification as either a standard galaxy (orange circles) or cluster-like dwarf (blue triangles). \textit{Center}: Same as left panel, but symbols are colored by the number of well-resolved, bound star clusters associated with the host halo. \textit{Right}: Same as the previous two panels, but symbols are colored by $f_{\star,\mathrm{cl}}$, the fraction of host halo stellar mass contained in clusters. Pink boxes mark the two galaxies highlighted in Figure \ref{fig:cld-definition}.}
    \label{fig:smhm-z9}
\end{figure*}

Well-resolved, bound star clusters are commonplace among CampFIRE-800 galaxies: of the $615$ galaxies at $z=8.9$ with $N_{\star} \geq 50$ star particles, $73\%$ host at least one cluster. Figure \ref{fig:smhm-z9} provides context for the multiplicity of clusters within CampFIRE-800 galaxies via the stellar mass--halo mass (SMHM) relations at the end of the simulation ($z=8.9$). In the left-hand SMHM relation, each point is a galaxy colored by its galaxy classification (see Section \ref{sec:cluster_identification_and_tracking:cluster_like_dwarfs_and_nuclear_clusters}) as either a cluster-like dwarf (blue) or a standard galaxy (orange). Cluster-like dwarfs, defined in Section \ref{sec:cluster_identification_and_tracking:cluster_like_dwarfs_and_nuclear_clusters} as any galaxy hosting an isolated galactocentric cluster, account for approximately $1/2$ ($300/615$) of galaxies with $M_{\star} > 4 \times 10^4\,\Msun$ and $1/4$ of the stellar mass in the box. They typically reside in atomic-cooling halos with $M_{\mathrm{vir}} \sim 10^8\mathrm{-}10^9\,\Msun$ and have stellar masses of $M_{\star} \lesssim 10^7\,\Msun$. Their halo-scale star formation efficiencies (gray contours) span $\epsilon_{\star} = M_{\star}/(f_b M_{\mathrm{vir}}) \sim 0.2\mathrm{-}20\%$. The remaining $315$ galaxies are standard, not dominated by a single isolated cluster. All galaxies with $M_{\star} \gtrsim 10^7\,\Msun$ and $M_{\mathrm{vir}} \gtrsim 2 \times 10^9\,\Msun$ fall under the ``standard'' classification, but standard galaxies also populate the region of the SMHM relation occupied by CLDs. The most massive galaxies in the simulation box are standard galaxies on a branch of the SMHM relation with $\epsilon_{\star} = 1\mathrm{-}10\%$ at $z=8.9$. The red hatched region marks $M_{\star} < 4 \times 10^4\,\Msun$, which corresponds to $N_{\star} < 50$ star particles, assuming $M_{\star}/N_{\star} = 800\,\Msun$ (in cases of significant mass loss from stellar evolution, $M_{\star}/N_{\star}$ can be slightly less than $800\,\Msun$). Low-mass galaxies that fall in this region likely contain fewer particles than the minimum number required to host a single well-resolved star cluster. Galaxies with zero star clusters are classified as standard.

In the center panel, each galaxy is colored by the number of resolved, bound clusters it contains. Cluster-like dwarfs always have exactly one cluster, by definition, while standard galaxies may have anywhere from $0$ to $112$ clusters at $z=8.9$. The number of clusters generally increases with the host halo mass and stellar mass: galaxies with $M_{\star} \lesssim 10^6\,\Msun$ have $0\mathrm{-}4$ clusters, galaxies with $10^6 \leq M_{\star}/\Msun < 10^7$ have $0\mathrm{-}11$ clusters, and $10^7 \leq M_{\star}/\Msun < 10^8\,\Msun$ galaxies have $6\mathrm{-}56$ clusters. The only galaxy in the volume with $M_{\star} > 10^8\,\Msun$ ($M_{\star} = 1.2 \times 10^8\,\Msun$ at $z=8.9$) hosts $112$ clusters, double the number of clusters in the second most massive galaxy.

In the right panel, each galaxy is colored by the fraction of stellar mass in resolved, bound star clusters at $z=8.9$, $f_{\star,\mathrm{cl}}$. Cluster-like dwarfs typically feature very high cluster mass fractions of $f_{\star,\mathrm{cl}} = 60\mathrm{-}90\%$, while standard galaxies exhibit a broader range, $f_{\star,\mathrm{cl}} = 0\mathrm{-}90\%$. In other words, halos hosting cluster-like dwarfs typically have little additional stellar mass beyond the single cluster, while standard galaxies have reservoirs of diffuse stellar mass that may rival or exceed the total mass in clusters. The highest cluster mass fractions typically occur in the lowest-mass cluster-forming halos: atomic-cooling halos with $M_{\mathrm{vir}} \sim 10^8\,\Msun$ frequently form CLDs with $f_{\star,\mathrm{cl}} > 80\%$. Conversely, the highest-mass galaxies in the simulated volume (with $M_{\mathrm{vir}} \gtrsim 10^9\,\Msun$) have moderate cluster mass fractions of $f_{\star,\mathrm{cl}} = 30\mathrm{-}60\%$.

The bend in the SMHM relation at $M_{\star} \sim10^7\,\Msun$ and $M_{\mathrm{vir}} \sim 10^9\,\Msun$ marks a transition in the typical morphology and cluster populations of our simulated galaxies. Below these thresholds, halos tend to form single isolated clusters that dominate the local stellar mass. At higher masses, galaxies feature many clusters in relatively close proximity, but they are typically accompanied by an extended, distributed background of stellar mass.

\begin{figure*}
    \centering
    \includegraphics[width=\textwidth]{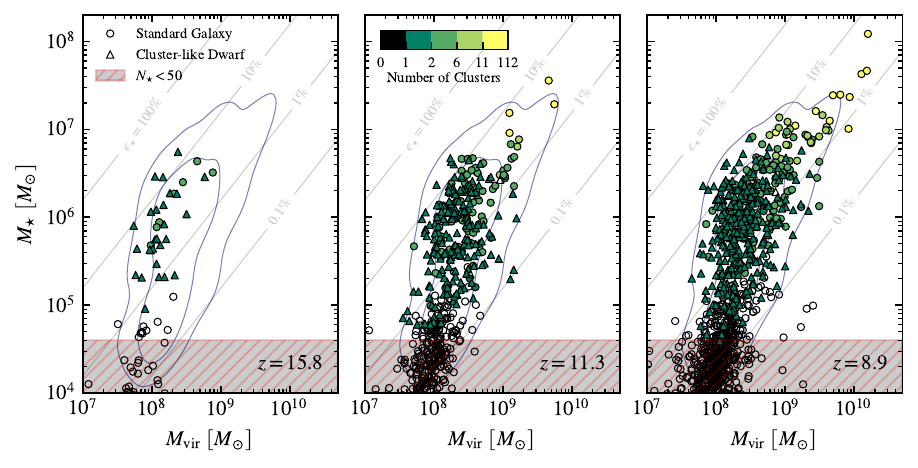}
    \caption{Stellar mass--halo mass relation for CampFIRE-800 galaxies at $z=15.8$, $11.3$, and $8.9$. As in the middle panel of Figure \ref{fig:smhm-z9}, symbol shape indicates galaxy classification and color indicates multiplicity of clusters (the right-hand panel here is identical to the middle panel of Figure \ref{fig:smhm-z9}). The navy blue contours enclose $68\%$ and $95\%$ of the $N_{\star}\geq 50$ galaxies at $z=8.9$ for direct comparison across redshift and are identical in each of the three panels.
    The stellar mass--halo mass relation shifts only slightly from $z \sim 16$ to $z \sim 11$ (by $\lesssim 0.4\unit{dex}$, to higher halo masses at fixed stellar mass) and is essentially unchanged from $z \sim 11$ to $z \sim 9$.}
    \label{fig:smhm-evolution}
\end{figure*}

Figure \ref{fig:smhm-evolution} demonstrates that the high-mass branch of the SMHM relation develops over the course of the simulation while the low-mass branch is in place at very early times. The three panels display the SMHM relation measured from simulated galaxies at $z=15.8$, $11.3$, and $8.9$ with each galaxy colored by the number of resident clusters, as in the center panel of Figure \ref{fig:smhm-z9}. At $z=15.8$, no dark matter halos exceed $M_{\mathrm{vir}} = 10^9\,\Msun$, so every star-forming galaxy lies on the low-mass branch of the SMHM relation. The few cluster-forming galaxies at $z=15.8$ exhibit similar characteristics to $z=8.9$ galaxies of similar halo and stellar masses: the majority are cluster-like dwarfs, with a minority of galaxies hosting $2\mathrm{-}6$ clusters. By $z=11.3$, the number of low-mass cluster-forming galaxies has grown dramatically, and the emergent signs of the high-mass SMHM branch are visible with $3$ galaxies exceeding $M_{\star} = 10^7\,\Msun$. Finally, on the familiar $z=8.9$ SMHM relation, $15$ galaxies exceed $M_{\star}=10^7\,\Msun$. As we will explore further in Section \ref{sec:cfe}, star formation in high-mass galaxies is often triggered by the hierarchical merging of lower-mass structures, such as cluster-like dwarfs, and their distributed background of unclustered stellar mass often originated in clusters.

\subsection{Sizes and Densities}
\label{sec:cluster-properties:sizes-and-densities}

\begin{figure}
    \centering
    \includegraphics[width=\columnwidth]{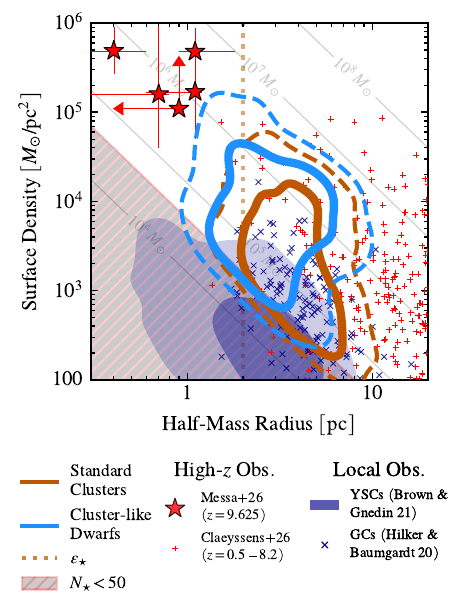}
    \caption{Cluster initial size--density relation in CampFIRE-800, compared with high- and low-redshift observations. Contours enclosing $68\%$ (solid) and $95\%$ (dashed) of our simulated standard clusters and cluster-like dwarfs are shown in orange and blue, respectively. Several sets of observational data are provided for comparison: $0.5 < z < 8.2$ star cluster compilation from \citet{claeyssens2026b}, the $z=9.625$ Cosmic Gems clusters from \citet{messa2026}, local-Universe young stellar clusters from \citet{brown2021}, and Milky Way globular clusters from \citet{baumgardt2020}. The red shaded region corresponds to $M_{\mathrm{cl}} < 4 \times 10^4\,\Msun$ in which our simulated clusters are poorly resolved with $N_{\mathrm{cl}} < 50$ member particles. The vertical dotted line marks the gravitational softening length of $\varepsilon_{\star} = 2\unit{pc}$.}
    \label{fig:surface-density-radius}
\end{figure}

The sizes of high-redshift star clusters are one of their biggest unknowns. Resolution constraints, both in observations and in large-volume cosmological simulations, make estimating their sizes a challenging process. The Cosmic Gems galaxy is a best-case scenario: extreme magnification has permitted constraints on the sizes of a few star clusters, which turn out to be massive and extremely compact \citep[$M_{\mathrm{cl}} \sim 10^6\,\Msun$, $R_{\mathrm{cl},50} \sim 1\,\mathrm{pc}$,][]{messa2026}. In simulations, star-by-star mass resolution and physical prescriptions for close encounters are required for accurate cluster sizes, but these methods are computationally prohibitive and are currently implemented only in simulations of isolated dwarf galaxies \citep{lahen2020}. In larger-volume simulations, simplifications must be made in mass and spatial resolution in the form of stellar-population-averaged star particles and gravitational softening. In the case of CampFIRE-800, a baryonic softening length of $\varepsilon_{\star}=2\unit{pc}$ prevents star clusters from relaxing to sub-pc sizes. Furthermore, when a cluster is forming from its natal gas cloud, the initial interparticle separation is limited to the minimum size of a gas kernel, $h_{\mathrm{gas}}^{\mathrm{min}} = 0.1\unit{pc}$. This limitation implies an upper limit on the surface density of a CampFIRE-800 star cluster of $\Sigma_{\star,\mathrm{max}} \sim  m_{\mathrm{baryon}}/(h_{\mathrm{gas}}^{\mathrm{min}})^2 = 8\times 10^4\,\Msun\unit{pc}^{-2}$. All Milky Way globular clusters, as well as the vast majority of local-Universe young stellar clusters, have surface densities at least one order of magnitude lower than $\Sigma_{\star,\mathrm{max}}$. However, in rare cases such as Cosmic Gems, high-redshift clusters are measured with extreme densities of $\Sigma_{\star} > 10^5\,\Msun\unit{pc}^{-2}$, challenging and exceeding $\Sigma_{\star,\mathrm{max}}$.

Given those caveats, we present the distribution of \textit{initial} cluster sizes and surface densities, measured at formation, across the CampFIRE-800 simulation ($9 \lesssim z \lesssim 20$, stacked) in Figure \ref{fig:surface-density-radius}. The $\Sigma_{\mathrm{cl},50}$--$R_{\mathrm{cl},50}$ joint distributions for standard clusters and cluster-like dwarfs are contoured with two lines, each, enclosing $68\%$ (solid) and $95\%$ (dashed) of the data. Generally, both standard clusters and cluster-like dwarfs are initially compact, with $R_{\mathrm{cl},50} \lesssim 10\unit{pc}$ regardless of mass. The lower limit on cluster size, influenced by the baryonic softening length and minimum gas kernel size, appears to be $R_{\mathrm{cl},50} \sim 1\unit{pc}$, or a half-mass diameter equal to $\varepsilon_{\star}$. Surface densities span from $\Sigma_{\star} \sim 100\,\Msun\unit{pc}^{-2}$ on the low end to very high values of $\Sigma_{\star} \sim 10^5\,\Msun\unit{pc}^{-2}$ on the high end, slightly surpassing the estimated upper limit $\Sigma_{\star,\mathrm{max}}$. Massive clusters with $M_{\mathrm{cl}} > 10^6\,\Msun$ are capable of reaching extremely compact sizes of $R_{\mathrm{cl},50} = 1\mathrm{-}2\unit{pc}$ at formation. Overall, standard clusters and CLDs have fairly similar distributions of initial radii and surface densities, but CLDs are, on average, slightly more compact and denser.

CampFIRE-800 reproduces the radii and densities observed in Milky Way globular clusters (dark blue crosses in Figure \ref{fig:surface-density-radius}), but contains a significant population of clusters with super-GC densities \citep{baumgardt2020}. Our low-mass clusters reproduce the high-mass end of the distribution of $R_{\mathrm{cl},50}$ and $\Sigma_{\star}$ measured in local-Universe young stellar clusters \citep[blue contours,][]{brown2021}. Given that the cluster abundances increase monotonically with decreasing mass (Fig. \ref{fig:cmf}), we expect that our simulation would reproduce the parameter space of lower-mass ($M_{\mathrm{cl}} \sim 10^3\mathrm{-}10^4\,\Msun$) YSCs with sufficient mass resolution.

The simulated clusters also reproduce the $R_{\mathrm{cl},50}$ and $\Sigma_{\star}$ values for the most compact high-redshift clusters cataloged in Claeyssens et al. (\citeyear{claeyssens2026b}; red crosses, Figure \ref{fig:surface-density-radius}). However, as mentioned previously, both the simulated clusters and observed clusters suffer from resolution limitations, and might be inaccurate for different reasons. So, we warn that the agreement seen in Figure \ref{fig:surface-density-radius} may not indicate accuracy. Compared with the Cosmic Gems clusters, the highest-resolution observations of high-$z$ clusters to date, our simulated clusters fail to reach the extreme observed densities or compact sizes \citep[$\Sigma_{\star} \approx 5 \times 10^5\,\Msun\unit{pc}^{-2}$, $R_{\mathrm{cl},50} \approx 1\,\mathrm{pc}$][]{messa2026}. It is possible that these observed values would be reproduced if the baryonic softening was reduced to $\varepsilon_{\star} \ll 1\unit{pc}$.

\section{Cluster Formation Efficiency}
\label{sec:cfe}

In Section \ref{sec:cluster-properties}, we presented distributions of cluster properties, such as their masses, sizes, and formation times. In this Section, we estimate the fractional contribution of massive, bound star clusters to star formation on galaxy-wide and cosmic scales. We achieve this by computing the instantaneous (Section \ref{sec:cfe:galaxy-scale-instantaneous-cfe}) and integrated (Section \ref{sec:cfe:galaxy-scale-integrated-cfe}) cluster formation efficiency for our sample of simulated galaxies, then the global CFE (Section \ref{sec:cfe:global-cfe}), considering all star formation in the simulation box. Finally, for direct comparison with JWST observations, we compute the instantaneous galaxy-scale cluster mass fraction in Section \ref{sec:cfe:instantaneous-cluster-mass-fraction}.

\subsection{Galaxy-scale Instantaneous CFE}
\label{sec:cfe:galaxy-scale-instantaneous-cfe}

\begin{figure*}
    \centering
    \includegraphics[width=0.833\textwidth]{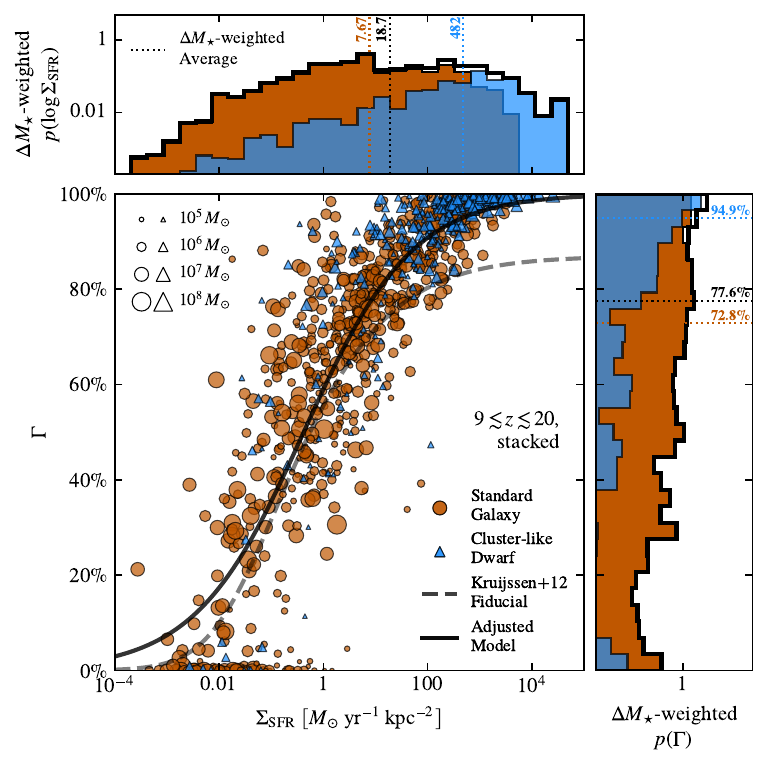}
    \caption{\textit{Main panel}: The \textit{instantaneous} cluster formation efficiency $\Gamma$ (the fraction of stars actively forming in bound clusters) plotted as a function of star formation rate surface density $\Sigma_{\mathrm{SFR}}$ for galaxies stacked across all snapshots ($9 \lesssim z \lesssim 20$) in CampFIRE-800. Both $\Gamma$ and $\Sigma_{\mathrm{SFR}}$ are computed using star formation in $15\unit{Myr}$ bins. Symbol shape and color indicates the galaxy classification as either standard (orange circles) or cluster-like dwarf (blue triangles), as in Figure \ref{fig:smhm-z9}. Symbol size represents galaxy stellar mass. The fiducial $\Gamma$--$\Sigma_{\mathrm{SFR}}$ relation from \citet{kruijssen2012} is shown as a dashed line, and the best-fit relation of the same functional form (Eq. \ref{eq:cfe-vs-sigma-sfr-fittable}) is shown as a solid line. Cluster formation efficiency clearly increases with $\Sigma_{\mathrm{SFR}}$. \textit{Top and right subpanels}: Marginal histograms for $\Gamma$ and $\Sigma_{\mathrm{SFR}}$. Histogram counts are weighted by $\Delta M_{\star}$ (the stellar mass formed over the last $15\unit{Myr}$ in each galaxy) so that they represent the total stellar mass formed in the simulation box by $z=8.9$ per $\Gamma$ or $\Sigma_{\mathrm{SFR}}$ bin. The $\Delta M_{\star}$-weighted averages (dotted horizontal/vertical lines) represent the typical $\Gamma$ or $\Sigma_{\mathrm{SFR}}$ environment of a newly-formed star particle in each galaxy class.}
    \label{fig:cfe-vs-SigmaSFR}
\end{figure*}

We seek to correlate cluster formation rates with observable quantities that can be estimated from observations of high-redshift galaxies. As mentioned in Section \ref{sec:introduction}, a commonly-used observable associated with clustered star formation is the \textit{star formation rate surface density}, defined for any galaxy in our simulation as 
\begin{equation}
\label{eq:sigma-sfr}
    \Sigma_{\mathrm{SFR}} = \frac{\mathrm{SFR}}{2 \pi R_{\mathrm{SF}}^2},
\end{equation}
where $\mathrm{SFR}=\Delta M_{\star}/\Delta t$ is the star formation rate over a short time $\Delta t$ and $R_{\mathrm{SF}}$ is the half-mass radius of the newly-formed body of stars. Since young stars typically dominate the UV emission in high-$z$ galaxies, we consider $R_{\mathrm{SF}}$ to be a proxy to the half-light radius, which is typically used in observational estimates of $\Sigma_{\mathrm{SFR}}$. In low-redshift galaxies, $\Sigma_{\mathrm{SFR}}$ is observed to correlate with the \textit{cluster formation efficiency} $\Gamma$, the fraction of stars actively forming in bound clusters. In our simulated galaxies, we compute the cluster formation efficiency as
\begin{equation}
\label{eq:cfe}
    \Gamma = \frac{\Delta M_{\star,\mathrm{cl}}(\Delta t)}{\Delta M_{\star}(\Delta t)},
\end{equation}
where $\Delta M_{\star}(\Delta t)$ is the newly-formed stellar mass over the past $\Delta t$ and $\Delta M_{\star,\mathrm{cl}}(\Delta t)$ is the subset of that newly-formed stellar mass associated with bound clusters. For our analysis, we choose $\Delta t = 15\unit{Myr}$, in alignment with the snapshot cadence and comparable to dynamical times in high-$z$ galaxies. We term this CFE (with $\Delta t = 15\unit{Myr}$) as \textit{instantaneous}, as it can vary greatly from one time bin to the next. For every galaxy, we compute $M_{\star}(\mathrm{age} < \Delta t)$ by summing the masses of all young star particles associated with the host halo having ages $< \Delta t$. Then, $\Delta M_{\star,\mathrm{cl}}(\Delta t)$ is the subset of newly-formed star particles associated with star clusters in our cluster catalogs. Note that for $15\unit{Myr}$ periods with no star formation ($\Delta M_{\star} = 0$), $\Gamma$ is indeterminate.

The center panel of Figure \ref{fig:cfe-vs-SigmaSFR} shows measurements of $\Sigma_{\mathrm{SFR}}$ and $\Gamma$ in galaxies throughout the CampFIRE-800 simulation. Here, we stack measurements from all simulation snapshots ($9 \lesssim z \lesssim 20$) and filter the galaxy sample from each snapshot to exclude those with $\Delta N_{\star} < 100$ newly-formed star particles ($\Delta M_{\star} \lesssim 8 \times 10^4\,\Msun$, $\mathrm{SFR} \lesssim 5 \times 10^{-3}\,\Msun\unit{yr}^{-1}$) to mitigate resolution-based errors. Each symbol in the scatterplot represents a galaxy; color and shape indicate galaxy classification as either standard (orange circles) or cluster-like dwarf (blue triangles), and size indicates the stellar mass at the time of measurement. Generally, $\Gamma$ increases with $\Sigma_{\mathrm{SFR}}$ in accordance with expectations. We overlay the fiducial $\Gamma$--$\Sigma_{\mathrm{SFR}}$ relation from \citet{kruijssen2012} (transcribed in Eq. \ref{eq:cfe-vs-sigma-sfr}) as a dashed gray line: it aligns with our simulated galaxies very well for $10^{-3} \lesssim \Sigma_{\mathrm{SFR},0} \lesssim 1$, but asymptotes to a lower value of $\Gamma$ at $\Sigma_{\mathrm{SFR}}$. To quantify the relation predicted by our simulation, we use non-linear least squares regression to fit a similar functional form to the data,
\begin{equation}
\label{eq:cfe-vs-sigma-sfr-fittable}
    \Gamma = (a + b\, \Sigma_{\mathrm{SFR,0}}^{\gamma})^{-1}\,,
\end{equation}
with three free parameters: coefficients $a$ and $b$, and exponent $\gamma$. Equation \ref{eq:cfe-vs-sigma-sfr-fittable} is the same functional form as Eq. \ref{eq:cfe-vs-sigma-sfr} with the coefficient on the third term set to zero (we find that the goodness of fit does not increase appreciably by including the third term). In the fitting procedure, we restrict $a \geq 1$ so that $\Gamma \leq 100\%$ at all $\Sigma_{\mathrm{SFR}}$. The parameters that yield the best-fit to the simulated galaxies are $a=1.000$, $b=0.695$, and $\gamma=-0.417$, and the best-fit curve is shown in Figure \ref{fig:cfe-vs-SigmaSFR} as a solid black curve. The predicted cluster formation efficiencies from the adjusted model match the fiducial model over most of the domain, but exceed the fiducial model by $\Delta \Gamma \sim 10\%$ at $\Sigma_{\mathrm{SFR},0} > 100$.

Our simulated galaxies frequently feature extremely high star formation surface densities relative to local-Universe star-forming galaxies. The marginal histogram in the upper panel of Figure \ref{fig:cfe-vs-SigmaSFR} reflects the total stellar mass formed in each bin of $\Sigma_{\mathrm{SFR}}$ over the history of the simulation, subdivided by galaxy classification. Standard galaxies, which form a wide diversity of cluster populations (see Section \ref{sec:cluster-properties-multiplicity}), feature $\Sigma_{\mathrm{SFR},0} = 10^{-3}\mathrm{-}10^3$, with a mass-weighted mean of $\Sigma_{\mathrm{SFR,0}} = 7.67$. Cluster-like dwarfs, which form single isolated clusters and little additional stellar mass, boast a mass-weighted mean of $\Sigma_{\mathrm{SFR,0}} = 482$. For comparison, we compute $\Sigma_{\mathrm{SFR}}$ for a sample of $\sim 10^4$ star-forming galaxies at $z < 0.3$ using size estimates from \citet{simard2011} and SFR estimates from \citet{brinchmann2004}. These local galaxies have a median SFR surface density of $\Sigma_{\mathrm{SFR,0}} = 9.6 \times 10^{-3}$; only $1.5\%$ of the sample exceeds $\Sigma_{\mathrm{SFR,0}} = 1$ and $0.3\%$ exceeds $\Sigma_{\mathrm{SFR}} = 100$. By contrast, \citet{morishita2024} analyze $\sim 10^2$ JWST galaxies at $5 \lesssim z \lesssim 14$, finding a median $\Sigma_{\mathrm{SFR,0}} = 8.3$. Our simulated galaxies reproduce the range of observed $\Sigma_{\mathrm{SFR}}$ in the high-redshift sample, with typical values $3\mathrm{-}4$ orders of magnitude higher than typical low-$z$ star-forming galaxies.

The marginal histogram of $\Gamma$ in the right panel of Figure \ref{fig:cfe-vs-SigmaSFR} shows the distribution of global stellar mass among bins of CFE, again subdivided by galaxy classification. The $M_{\star}$-weighted mean value of the combined distribution is a particularly relevant quantity: the \textit{global}, \textit{integrated} CFE $f_{\mathrm{global},\mathrm{cl}}^{\prime}$, the fraction of all star formation throughout the simulation that occurred in bound star clusters (measured using galaxies with $\Delta N_{\star}\geq 100$, see Section \ref{sec:cfe:global-cfe} for more details). For all galaxies, including standard galaxies and cluster-like dwarfs, the mean of the $\Delta M_{\star}$-weighted $\Gamma$ distribution yields $f_{\mathrm{global},\mathrm{cl}}^{\prime} = 77.6\%$ (black dotted line), strikingly higher than typical values at low redshift \citep[$2\mathrm{-}20\%$,][]{kruijssen2012}. The mean $\Gamma$ values for the two galaxy subpopulations are $f_{\mathrm{global},\mathrm{cl}}^{\prime} = 72.8\%$ (yellow dotted line) and $f_{\mathrm{global},\mathrm{cl}}^{\prime} = 94.9\%$ for standard galaxies and CLDs, respectively.

Since $\Gamma$ only depends on the mass in recently-formed star clusters, it is less sensitive to numerical inaccuracies in cluster mass-loss rates than measurements of the total cluster mass fraction ($f_{\star,\mathrm{cl}} = M_{\star,\mathrm{cl}}/M_{\star}$, see Section \ref{sec:cfe:instantaneous-cluster-mass-fraction}). Still, numerical or physical disruption is possible on $15\unit{Myr}$ timescales. In fact, it is possible for a cluster to form and disrupt in the $15\unit{Myr}$ span between snapshots; in these case, the clusters cannot be cataloged or incorporated into measurements of $\Gamma$. Therefore, measurements of $\Gamma$ would only increase with shorter snapshot spacing. Furthermore, $M \lesssim 4 \times 10^4\,\Msun$ clusters are not sufficiently resolved in the simulation, so they are not incorporated into $\Gamma$ measurements, either. Increasing the mass resolution would likely increase $\Gamma$, as well, assuming the mass of $M_{\mathrm{cl}} \gtrsim 4 \times 10^4\,\Msun$ clusters would not decrease.

\subsection{Galaxy-scale Cluster-born Mass Fraction} 
\label{sec:cfe:galaxy-scale-integrated-cfe}

\begin{figure*}
    \centering
    \includegraphics[width=\textwidth]{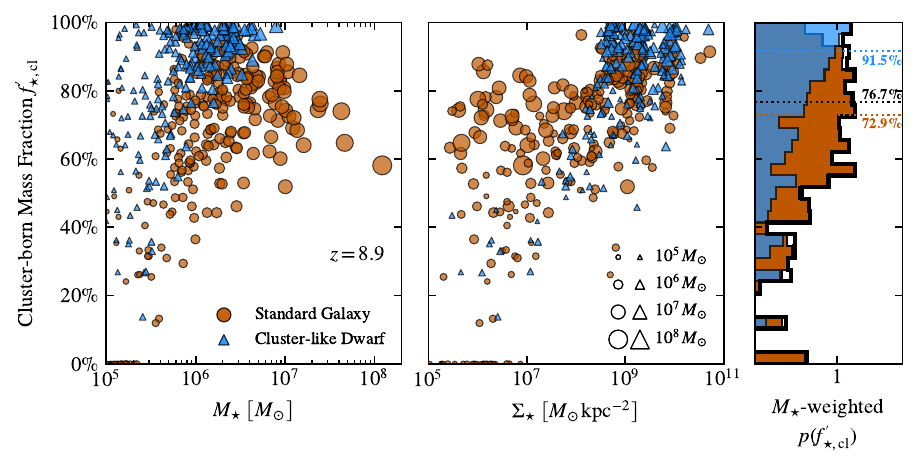}
    \caption{The cluster-born mass fraction $f_{\star,\mathrm{cl}}^{\prime}$ (the fraction of stellar mass formed in bound clusters over the entire formation history of a galaxy) of each $M_{\star}>10^5\,\Msun$ galaxy in CampFIRE-800, measured at the last simulation snapshot, $z=8.9$. Galaxies are sized and colored as in Figure \ref{fig:cfe-vs-SigmaSFR}. The cluster-born mass fraction is plotted against galaxy stellar mass $M_{\star}$ (\textit{left}) and stellar mass surface density $\Sigma_{\star}$ (\textit{center}), also measured at $z=8.9$. The histogram counts of $f_{\star,\mathrm{cl}}^{\prime}$ (\textit{right}) are weighted by $M_{\star}$ so that they represent the total stellar mass formed in each bin of $f_{\star,\mathrm{cl}}^{\prime}$ at $z=8.9$. Overall, a very high fraction (77\%) of stars in galaxies are born in clusters, while 92\% of star formation in cluster-like dwarfs occurs in bound clusters. Bound clusters account for 73\% of stars formed in standard galaxies.}
    \label{fig:cluster-born-mass-fraction-vs-x}
\end{figure*}

In addition to the instantaneous cluster formation efficiency, which fluctuates on $\sim 15\unit{Myr}$ timescales, we can compute the net contribution of bound clusters over the entire formation history of each galaxy. We define the galaxy-scale \textit{cluster-born mass fraction} as
\begin{equation}
\label{eq:integrated-cfe}
    f_{\star,\mathrm{cl}}^{\prime} = \frac{M_{\star,\mathrm{cl}}^{\prime}}{M_{\star}}   
\end{equation}
where $M_{\star,\mathrm{cl}}^{\prime}$ is the cluster-born stellar mass. We compute $M_{\star,\mathrm{cl}}^{\prime}$ by comparing the list of halo-associated star particles with the list of star particles associated with a young ($\mathrm{age} < 15\unit{Myr}$), resolved, bound cluster \textit{at any time in the past}, regardless of their current membership status. The cluster-born mass fraction is essentially an integrated cluster formation efficiency computed over all progenitor galaxies. While $f_{\star,\mathrm{cl}}^{\prime}$ cannot be directly measured in observations, we compute it in our simulation to predict the integrated past influence of clusters on high-$z$ galaxies.

In Figure \ref{fig:cluster-born-mass-fraction-vs-x}, we compute $f_{\star,\mathrm{cl}}^{\prime}$ for every $M_{\star} > 10^5\,\Msun$ galaxy at $z=8.9$ and provide a stellar-mass-weighted histogram in the right panel. Similarly to the $\Gamma$ histogram in Figure \ref{fig:cfe-vs-SigmaSFR}, weighting histogram counts by $M_{\star}$ yield histogram values that represent the global stellar mass formed in each bin of $f_{\star,\mathrm{cl}}^{\prime}$. Most of the stellar mass in the box formed in galaxies with high cluster-born mass fractions: $96\%$ ($56\%$) of stellar mass formed in galaxies with $f_{\star,\mathrm{cl}}^{\prime} > 50\%\, (80\%)$. The mass-weighted mean cluster-born mass fraction among all $M_{\star} > 10^5\,\Msun$ galaxies is $f_{\star,\mathrm{cl}}^{\prime} = 76.7\%$. Like Figure \ref{fig:cfe-vs-SigmaSFR}, the histogram is subdivided into contributions from the two galaxy subtypes. The distribution of $f_{\star,\mathrm{cl}}^{\prime}$ for cluster-like dwarfs tends strongly toward unity, with a mass-weighted average of $f_{\star,\mathrm{cl}}^{\prime} = 91.5\%$. Compared to CLDs, standard galaxies typically form a smaller fraction of their stars in clusters, with significant stellar mass contributions from galaxies down to $f_{\star,\mathrm{cl}}^{\prime} \approx 50\%$; their mass-weighted average is $f_{\star,\mathrm{cl}}^{\prime} = 72.9\%$.

In the left and center panels of Figure \ref{fig:cluster-born-mass-fraction-vs-x}, we plot $f_{\star,\mathrm{cl}}^{\prime}$ against the galaxy stellar mass $M_{\star}$ and surface density $\Sigma_{\star}$, respectively. Each symbol is colored by galaxy classification and sized by stellar mass as in Figure \ref{fig:cfe-vs-SigmaSFR}. Immediately, we see that every galaxy with $M_{\star} \geq 10^6\,\Msun$ has a cluster-born mass fraction of $f_{\star,\mathrm{cl}}^{\prime} \gtrsim 40\%$, and CLDs with $M_{\star} > 10^6\,\Msun$ have $f_{\star,\mathrm{cl}}^{\prime} > 70\%$. At $M_{\star} < 10^6\,\Msun$, cluster-born mass fractions drop for both galaxy populations, possibly due to resolution limitations ($N_{\star} \lesssim 10^3$). The most massive galaxies in the simulation volume at $z=8.9$ ($M_{\star} \sim 10^7\mathrm{-}10^8\,\Msun$) have cluster-born mass fractions of $f_{\star,\mathrm{cl}}^{\prime} = 50\mathrm{-}90\%$, with the most massive galaxy on the lower end at $f_{\star,\mathrm{cl}}^{\prime} = 58\%$. The $f_{\star,\mathrm{cl}}^{\prime}$--$\Sigma_{\star}$ scatterplot features a ``boot'' or ``L'' shape among $M_{\star}>10^6\,\Msun$ galaxies. Extremely high surface densities of $\Sigma_{\star} \sim 10^9\,\Msun\unit{kpc}^{-2}$ are associated with the highest cluster-born mass fractions ($f_{\star,\mathrm{cl}}^{\prime} \approx 100\%$) in both standard galaxies and cluster-like dwarfs. These high surface densities and cluster-born mass fractions naturally come about after the formation of a mass-dominant cluster, a cluster that contains more than half of the galaxy stellar mass and, thus, strongly skews the galaxy radius $R_{\star,50}$ toward small values. Both cluster-like dwarfs and standard galaxies can contain mass-dominant clusters; a galaxy is only classified as a CLD if the cluster is isolated. Some diffuse galaxies with $\Sigma_{\star} \sim 10^6\,\Msun\unit{kpc}^{-2}$ also exhibit high efficiencies up to $f_{\star,\mathrm{cl}}^{\prime} \approx 90\%$, showing that $\Sigma_{\star}$ is not a good indicator of cluster formation history. Like the $M_{\star}$ panel, the tail to low $f_{\star,\mathrm{cl}}^{\prime}$ values is populated by low-mass, diffuse ($\Sigma_{\star} \lesssim 10^7\,\Msun\unit{kpc}^{-2}$) galaxies that may suffer from resolution-related inaccuracies.

\subsection{Global CFE}
\label{sec:cfe:global-cfe}

\begin{figure}
    \centering
    \includegraphics[width=0.9\columnwidth]{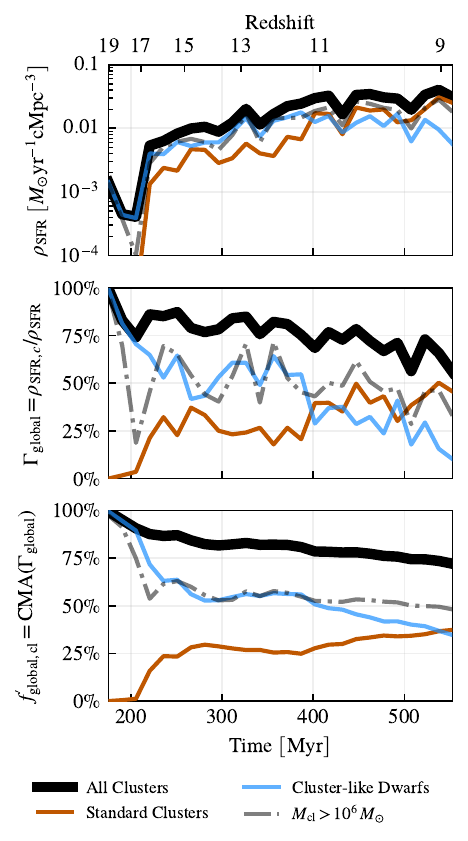}
    \caption{\textit{Top}: the global star formation rate density $\rho_{\mathrm{SFR}}$ in star clusters (black line) computed in $15\unit{Myr}$ time bins. The SFRD in three star cluster subpopulations are also provided: standard clusters (orange), cluster-like dwarfs (blue), and massive $M_{\mathrm{cl}} > 10^6\,\Msun$ clusters (gray dashed).  \textit{Center}: the global cluster formation efficiency $\Gamma_{\mathrm{global}}$, defined as the ratio of the SFRD in star clusters to the total SFRD. Here, the orange, blue, and gray lines indicate the fraction of global star formation that occurs in the cluster subtypes, \textit{not} a galaxy-scale efficiency as in Figure \ref{fig:cfe-vs-SigmaSFR}. \textit{Bottom}: the global cluster-born mass fraction $f_{\mathrm{global},\mathrm{cl}}^{\prime}$, or the fraction of global star formation \textit{up to a given time} that occurred in the cluster subtypes. $f_{\mathrm{global},\mathrm{cl}}^{\prime}$ is equal to a $\Delta M_{\star}$-weighted cumulative moving average (CMA) of $\Gamma_{\mathrm{global}}$. Cluster-like dwarfs initially contribute the majority of the global SFRD, but become subdominant at $z \lesssim 11$. By $z \sim 9$, $72\%$ of stars originated in clusters with $M_{\mathrm{cl}} \gtrsim 4 \times 10^4 \,\Msun$, and $48\%$ comes from massive clusters with $M_{\rm cl} > 10^6\,\Msun$.}
    \label{fig:global-cfe}
\end{figure}

In the previous two subsections, we reported the cluster formation efficiency and cluster-born mass fraction on the scale of individual galaxies within the CampFIRE-800 volume. In this section, we move to quantify the global, simulation-wide cluster formation efficiency across cosmic time. The global CFE, $\Gamma_{\mathrm{global}}$, is computed via Equation \ref{eq:cfe}, but $\Delta M_{\star}$ is computed over the entire simulation box instead of individual galaxies. We use the term ``global'' here with the caveat that the star cluster populations in the $(5\unit{cMpc})^3$ CampFIRE-800 volume may not fully represent cosmic averages. For example, the box-wide dark matter content is slightly overdense relative to the cosmic mean ($\delta_{\mathrm{CF}} = (\bar{\rho}_{\mathrm{CF}}/\bar\rho) -1 \approx 0.4$) and the box contains no galaxies more massive than $M_{\star} \sim 10^8\,\Msun$ at $z \sim 9$. However, we maintain that the simulation contains a cosmologically representative sample of cluster-forming environments among its $M_{\star}=10^5\mathrm{-}10^8\,\Msun$ galaxies and should be able to produce globally-averaged star cluster properties with good accuracy.

With $\Delta M_{\star} = \Delta M_{\mathrm{global}}$, we can divide the numerator and denominator of Eq. \ref{eq:cfe} by $V \Delta t$, where $V$ is the simulation volume, to yield $\Gamma_{\mathrm{global}} = \rho_{\mathrm{SFR},\mathrm{cl}}/\rho_{\mathrm{SFR}}$, the star formation rate density (SFRD) in clusters divided by the total SFRD. The upper panel of Figure \ref{fig:global-cfe} plots the SFRD in clusters throughout the history of the CampFIRE-800 simulation as a thick black line. Star formation in standard clusters, cluster-like dwarfs, and massive $M_{\mathrm{cl}} > 10^6\,\Msun$ are orange, blue, and gray dashed lines, respectively, as in Figure \ref{fig:number-densities}. Global star formation in clusters increases over the course of the simulation, from $\rho_{\mathrm{SFR},0} \sim 10^{-3}$ at $z \sim 20$ to $\rho_{\mathrm{SFR},0} \approx 0.03$ at the simulation end, where $\rho_{\mathrm{SFR},0} = \rho_{\mathrm{SFR}} / (M_{\odot}\unit{yr}^{-1}\unit{cMpc}^{-3})$. The SFRD in cluster-like dwarfs is initially dominant over standard clusters, but stalls out at $\rho_{\mathrm{SFR,0}} \approx 0.01$ at $z \lesssim 13$. On the other hand, the SFRD in standard clusters continues to increase over the course of the simulation, overtaking the SFRD in CLDs at $z \sim 11$. The SFRD in massive clusters tracks the SFRD in all clusters, matching the SFRD in CLDs at $z \lesssim 11$ and the SFRD in standard clusters at $z \gtrsim 11$.

In the center panel of Figure \ref{fig:global-cfe}, the SFRD in clusters and cluster-like dwarfs is normalized to the total SFRD in all stars to yield $\Gamma_{\mathrm{global}}$, the fraction of global star formation actively occurring in each cluster subtype (on 15-Myr timescales). The global CFE (black line) remains high throughout the simulation, never dipping below $\Gamma_{\mathrm{global}} = 50\%$ at any snapshot. However, $\Gamma_{\mathrm{global}}$ declines from $\gtrsim 75\%$ at $z \gtrsim 11$ to $\approx 55\%$ at $z\sim 9$. The decline is driven by the constant SFRD in cluster-like dwarfs at $z \lesssim 13$ while the total SFRD in all stars continues to increase: the fraction of star formation in CLDs declines from $\gtrsim 50\%$ at $z \gtrsim 11$ to $\sim 15\%$ at $z \sim 9$. Meanwhile, the fraction of global star formation in standard clusters increases throughout the simulation to $\sim 50\%$ at $z \sim 9$, but this rate of increase is not enough to make up for the constant SFRD in CLDs. The global CFE in massive $M_{\mathrm{cl}} > 10^6\,\Msun$ clusters is strikingly high throughout the simulation, oscillating about $\Gamma_{\mathrm{global}} = 50\%$. We emphasize that the $\Gamma_{\mathrm{global}}$ values for clusters in standard galaxies and cluster-like dwarfs are \textit{not} galaxy-scale cluster formation efficiencies like those reported in Sections \ref{sec:cfe:galaxy-scale-instantaneous-cfe} and \ref{sec:cfe:galaxy-scale-integrated-cfe}.

In the bottom panel of Figure \ref{fig:global-cfe}, we plot the global cluster-born mass fraction, $f_{\mathrm{global},\mathrm{cl}}^{\prime}$, as a function of time. This quantity expresses the fraction of all star formation in the simulation \textit{up until a given time} that occurred in resolved, bound clusters, analogous to $f_{\star,\mathrm{cl}}^{\prime}$ introduced in Section \ref{sec:cfe:galaxy-scale-integrated-cfe}. It can be understood as a cumulative moving average of $\Gamma_{\mathrm{global}}$. The trend lines of $f_{\mathrm{global},\mathrm{cl}}^{\prime}$ follow those in $\Gamma_{\mathrm{global}}$, but lag behind due to the cumulative nature of the quantity. By the end of the simulation, $\sim 75\%$ of all cumulative star formation in the simulation spawned in clusters, subdivided almost evenly between standard clusters and cluster-like dwarfs. Furthermore, $\sim 50\%$ of all cumulative star formation originated in massive $M_{\mathrm{cl}} > 10^6\,\Msun$ clusters. 

The $z=8.9$ value of $f_{\mathrm{global,cl}}^{\prime}$ in Figure \ref{fig:global-cfe} is essentially the same quantity as the $\Delta M_{\star}$-weighted average in Figure \ref{fig:cfe-vs-SigmaSFR} and the $M_{\star}$-weighted average in Figure \ref{fig:cluster-born-mass-fraction-vs-x}: the global fraction of $z>9$ star formation that occurred in resolved, bound clusters. However, there are minor differences in the sets of star particles used for the three calculations that result in values that differ by $1\mathrm{-}5\%$. For the $z=8.9$ value of the black line in Figure \ref{fig:global-cfe}, we use all star particles in the simulation box, regardless of their association (or not) with a dark matter halo, and find $f_{\mathrm{global,cl}}^{\prime}(z=8.9) \approx 72\%$. In Figure \ref{fig:cluster-born-mass-fraction-vs-x}, we analyze galaxy properties, so we only use star particles that are associated with a dark matter halo with $M_{\star} \geq 10^5\,\Msun$ at $z=8.9$. This cut excludes $\sim5\%$ of star particles in the box which, themselves, have a small cluster-born mass fraction of $f_{\star,\mathrm{cl}}^{\prime} = 19\%$. Because a small subset of mostly unclustered star particles is omitted, the estimate in Figure \ref{fig:cluster-born-mass-fraction-vs-x} increases to $f_{\mathrm{global,cl}}^{\prime} \approx 77\%$. In Figure \ref{fig:cfe-vs-SigmaSFR}, the particle set is further restricted to well-resolved starbursts of $\Delta N_{\star} \geq 100$ ($\Delta M_{\star} \gtrsim 8 \times 10^4\,\Msun$) in the $15\unit{Myr}$ time spans between snapshots. This criterion filters an additional $\sim1\%$ of the global set of star particles, and the resulting global cluster-born mass fraction is the highest of the three estimates, $f_{\mathrm{global,cl}}^{\prime} \approx 78\%$.

\subsection{Instantaneous Cluster Mass Fractions}
\label{sec:cfe:instantaneous-cluster-mass-fraction}

\begin{figure*}
    \centering
    \includegraphics[width=0.833\textwidth]{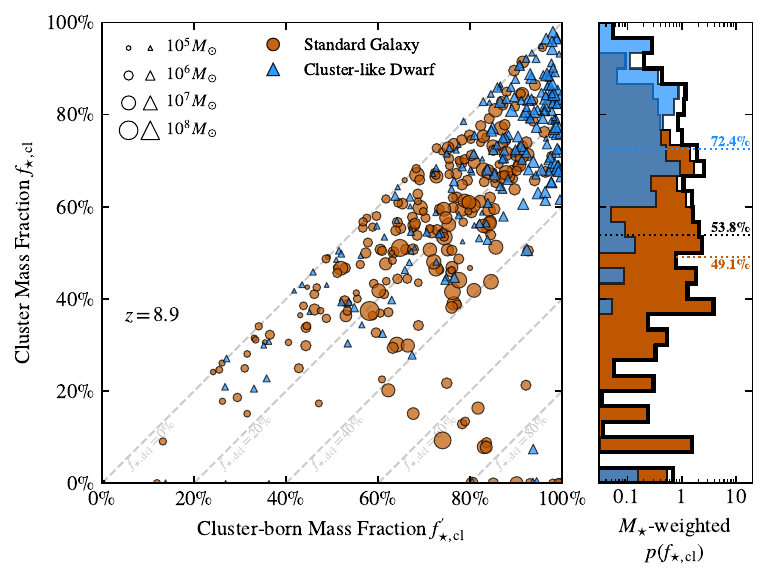}
    \caption{\textit{Left}: The instantaneous cluster mass fraction $f_{\star,\mathrm{cl}} = M_{\star,\mathrm{cl}}/M_{\star}$ plotted against the cluster-born mass fraction $f_{\star,\mathrm{cl}}^{\prime}$ for $M_{\star}>10^5\,\Msun$ galaxies at $z=8.9$. Gray dashed lines indicate the fractional contribution of disrupted clusters to the galaxy stellar mass, $f_{\star,\mathrm{dcl}}$. Symbols are colored by galaxy classification and sized by stellar mass, as in Figure \ref{fig:cluster-born-mass-fraction-vs-x}. The bulk of the galaxy population has $0\% < f_{\star,\mathrm{dcl}} < 40\%$, indicating that much of the mass formed in clusters remains in clusters. \textit{Right}: Marginal histograms of $f_{\star,\mathrm{cl}}$, weighted by $M_{\star}$. $M_{\star}$-weighted averages of $f_{\star,\mathrm{cl}}$ within each galaxy subpopulation are indicated by horizontal dotted lines.}
    \label{fig:cluster-born-mass-fraction-vs-f_c}
\end{figure*}

In Sections \ref{sec:cfe:galaxy-scale-instantaneous-cfe}--\ref{sec:cfe:global-cfe}, we introduced four quantities ($\Gamma$, $f_{\star,\mathrm{cl}}^{\prime}$, $\Gamma_{\mathrm{global}}$, $f_{\mathrm{global},\mathrm{cl}}^{\prime}$) that depend only on young clusters with ages $< 15\unit{Myr}$. These quantities are physically meaningful probes of underlying gas physics at early times and numerically accurate, as they are not subject to numerical uncertainties in cluster mass loss rates at $\mathrm{age} > 15\unit{Myr}$. However, they are difficult or impossible to measure in observations of high-redshift galaxies. Instead, the \textit{cluster mass fraction}, 
\begin{equation}
    f_{\star,\mathrm{cl}} = \frac{M_{\star,\mathrm{cl}}}{M_{\star}},
\end{equation}
where $M_{\star,\mathrm{cl}}$ is the total mass in clusters (of any age), is feasible in some observations of high-redshift galaxies in which the clusters can be distinguished from their host galaxies \citep[e.g.,][]{claeyssens2025}. The cluster mass fraction is related to the cluster-born mass fraction (Eq. \ref{eq:integrated-cfe}) as
\begin{equation}
\label{eq:clusterborn-equals-clusters-plus-dissolved}
    f_{\star,\mathrm{cl}}^{\prime} = f_{\star,\mathrm{cl}} + f_{\star,\mathrm{dcl}}
\end{equation}
where $f_{\star,\mathrm{dcl}}$ is the mass fraction in \textit{dissolved} clusters. Intuitively, Eq. \ref{eq:clusterborn-equals-clusters-plus-dissolved} states that a subset of star particles originating in clusters remain cluster-bound, and the remainder have disrupted from their cluster host.

Figure \ref{fig:cluster-born-mass-fraction-vs-f_c} plots $f_{\star,\mathrm{cl}}$ against $f_{\star,\mathrm{cl}}^{\prime}$ for all $M_{\star}>10^5\,\Msun$ galaxies at $z=8.9$ in the same style as Figures \ref{fig:cfe-vs-SigmaSFR} and \ref{fig:cluster-born-mass-fraction-vs-x}. Gray dashed lines indicate $f_{\star,\mathrm{dcl}}$, the contribution of disrupted clusters to the galaxy stellar mass. For most galaxies with a high cluster-born mass fraction $f_{\star,\mathrm{cl}}^{\prime} > 50\%$, the mass in disrupted clusters does not exceed $f_{\star,\mathrm{dcl}}=40\%$ of the $z=8.9$ stellar mass. Surviving cluster-like dwarfs typically retain most of their cluster-born mass, with a weighted mean mass fraction of $f_{\star,\mathrm{cl}} = 72.4\%$ at $z=8.9$ ($f_{\star,\mathrm{dcl}} \approx 19\%$). Standard galaxies show a slightly higher mass fraction in disrupted clusters ($f_{\star,\mathrm{dcl}} \approx 24\%$), retaining a cluster mass fraction of only $f_{\star,\mathrm{cl}} = 49.1\%$ at $z=8.9$, on average. Intuitively, cluster-like dwarfs are less likely experience stronger tidal forces and more frequent collisions with other substructure in their host galaxy than standard clusters, lengthening their survival times, on average. Though most galaxies have not lost a majority of their bound cluster mass by $z=8.9$, we observe a few examples of $f_{\star,\mathrm{dcl}} = 50\mathrm{-}100\%$, wherein the majority of stellar mass was born in clusters, but very little remains bound. Additionally, a small population of points lies at the origin in the lower left, corresponding to galaxies that never formed a well-resolved, bound cluster before $z=8.9$.

\begin{figure*}
    \centering
    \includegraphics[width=\textwidth]{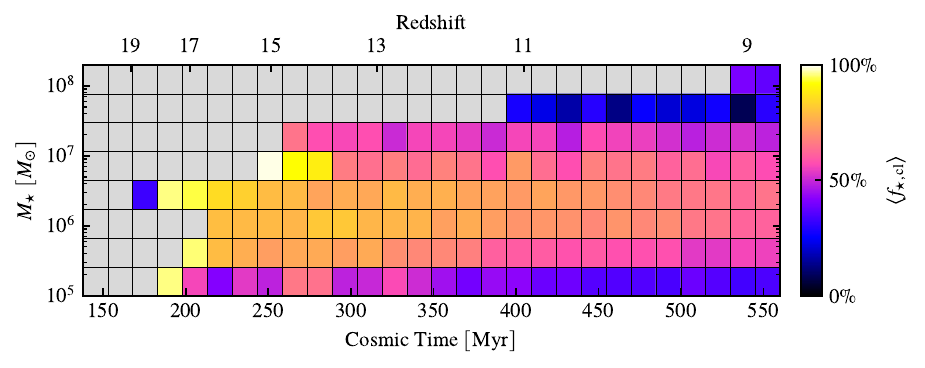}
    \caption{Average cluster mass fraction $f_{\star,\mathrm{cl}} = M_{\star,\mathrm{cl}}/M_{\star}$ of $M_{\star}>10^5\,\Msun$ galaxies in bins of stellar mass and cosmic time. Grid colors indicate the unweighted average value of $f_{\star,\mathrm{cl}}$ among all galaxies that fall in each bin; gray-colored grid cells indicate empty bins. The cluster mass fraction tends to decrease as cosmic time increases and at higher galaxy stellar masses  ($M_{\star} \gtrsim 10^6\,\Msun$). In the most massive galaxies at $z \lesssim 11$, clusters are a subdominant portion of the total stellar mass.}
    \label{fig:fc-grid}
\end{figure*}

Figure \ref{fig:fc-grid} shows the average values of $f_{\star,\mathrm{cl}}$ in galaxies throughout the CampFIRE-800 simulation on a grid of stellar mass and cosmic time, colored in the same way as in the right panel of Figure \ref{fig:smhm-z9}. The cluster mass fraction is highest at high redshifts $z \gtrsim 13$, during which the star formation rate density is dominated by cluster-like dwarfs (see Figure \ref{fig:global-cfe}). The first galaxies in the simulation box are mostly cluster-like dwarfs with very little additional stellar mass beyond an isolated mass-dominant cluster. Over time, $f_{\star,\mathrm{cl}}$ tends to decrease in all bins of stellar mass. As more massive $M_{\star} \gtrsim 3 \times 10^7\,\Msun$ galaxies emerge at $z \lesssim 11$, their cluster mass fractions are lower than $M_{\star} \lesssim 10^7\,\Msun$ galaxies, with $f_{\star,\mathrm{cl}} \lesssim 50\%$. These galaxies are typically more spatially extended, lower in $\Sigma_{\mathrm{SFR}}$, and, as discussed in Section \ref{sec:cfe:galaxy-scale-instantaneous-cfe}, have low instantaneous cluster formation efficiencies. We also observe low $f_{\star,\mathrm{cl}}$ in $M_{\star} \lesssim 3 \times 10^5\,\Msun$ galaxies ($f_{\star,\mathrm{cl}} < 50\%$ at $z \lesssim 11$) relative to those with $M_{\star} \sim 10^6\,\Msun$. These galaxies are less than 10 times the stellar mass of a single well-resolved cluster; it is possible that, with higher mass resolution, lower-mass clusters would populate these galaxies and increase $f_{\star,\mathrm{cl}}$.

\section{Discussion}
\label{sec:discussion}

As detailed in Section \ref{sec:cfe:galaxy-scale-instantaneous-cfe}, we observe high galaxy-scale cluster formation efficiencies throughout the CampFIRE-800 simulation, with a mass-weighted average efficiency of $\Gamma = 77.6\%$ across all $M_{\star} > 10^5\,\Msun$ galaxies at redshifts $9 \lesssim z \lesssim 20$. This means that $\sim 75\%$ of all star formation in the simulation ($z \ge 8.9$) occurred in bound star clusters with at least $M_{\mathrm{cl}} \gtrsim 4 \times 10^4\,\Msun$, and further, $\sim 50\%$ of all star formation occurred in $M_{\mathrm{cl}} > 10^6\,\Msun$ clusters. For comparison, in a large-volume ($34^3\unit{cMpc}^3$) cosmological simulation of $\sim3000$ galaxies with $M_{\star} > 2 \times 10^7\,\Msun$ and local CFE determined analytically from natal gas conditions, \citet{joschko2024} predict that the cosmic formation rate density of $M_{\mathrm{cl}} > 10^5\,\Msun$ clusters is $\sim 5\mathrm{-}10\%$ of the global SFRD at $z \sim 10$. This fraction is significantly lower than predictions in CampFIRE-800, possibly owing to the lower-resolution interstellar medium in the underlying EAGLE simulation or the environmentally-dependent ICMF model. Our simulation predicts that a distinctly high fraction of stars originate in massive clusters, and further, that massive clusters can form in dark matter halos with masses as low as  $M_{\mathrm{vir}} \sim 10^8\,\Msun$. Furthermore, CFE values are likely to increase with higher spatial and temporal resolution: neither $M_{\rm cl} \lesssim 4 \times 10^4\,\Msun$ clusters nor clusters that form and dissolve between snapshots are included in our CFE predictions.

The abundance of massive star clusters in high-redshift galaxies has important consequences for global chemical enrichment, black hole seeding, and ionizing radiation. Stellar collisions in dense high-$z$ star clusters may form very massive ($M > 100\,\Msun$) or even supermassive ($M > 10^4\,\Msun$) stars at their centers \citep{freitag2006,denissenkov2014,gieles2018,vergara2025,williams2026} with unique metal abundances, such as nitrogen enhancement \citep{charbonnel2023}. Subsequently, massive stars can seed intermediate-mass black holes (IMBHs) that may quickly accrete mass in the dense cluster cores \citep{gonzalezprieto2024,kritos2026}. In the feedback-free burst framework, \citet{dekel2025} postulate that the formation of a large number of IMBHs in dense star clusters could provide an avenue for the rapid growth of supermassive black holes observed with surprisingly-high masses at high redshift. 

Furthermore, abundant massive cluster formation may contribute to a rapid build-up of stellar mass in massive galaxies; in Section \ref{sec:cluster-properties:formation-and-survival-times}, we showed that age spreads of $\lesssim 3\unit{Myr}$ in massive clusters implied star formation rates of $\mathrm{SFR}\gtrsim 1\,\Msun\unit{yr}^{-1}$. Massive clusters are also expected to contribute an appreciable share of ionizing photons during cosmic reionization \citep{ricotti2002,boylan-kolchin2018,ma2021}. An analysis of the implications of our measured abundance of massive clusters on cosmic chemical enrichment, IMBH formation, and reionization is left for future work, but our results indicate that massive clusters may form at very early times ($z \sim 20$, see Figure \ref{fig:mass-vs-form-time}) and are likely an important mode of star formation throughout the high-redshift Universe.

In addition to predicting enhanced formation of bound clusters at all masses, our simulation also yields cluster mass functions with a shallow low-mass slope of $\beta = -1.23$ (or $\beta=-1.36$, omitting cluster-like dwarfs). Along with an ICMF truncation mass of $M_{\mathrm{crit}} \approx 3 \times 10^6\,\Msun$, the simulation therefore predicts an enhancement of $M_{\mathrm{cl}} > 10^6\,\Msun$ relative to the typical scale-free $\beta\approx-2$ distributions observed in nearby galaxies. In a $z\geq6$ simulation of a massive galaxy with similar mass resolution to CampFIRE-800, \citet{thompson2026} recently found a similar ICMF, with a best-fit slope of $\beta=-1.54 \pm 0.02$ and a truncation mass of $M_{\mathrm{crit}} \approx 6 \times 10^6\,\Msun$ for their fiducial run. Some observational evidence for an enhancement in the ICMF at $M_{\mathrm{cl}} \sim 10^6\,\Msun$ comes from the Cosmic Gems galaxy, wherein five clusters with $M_{\mathrm{cl}} \sim 10^6\,\Msun$ account for $\sim 1/3$ of the estimated mass of the galaxy \citep{vanzella2026}. However, evidence for a shallow cluster mass function at high redshift among different studies is not conclusive. Unlike the ICMF truncation mass, the ICMF slope correlates only weakly, at best, with the ambient star formation rate surface density \citep{adamo2020}. Some recent high-redshift simulations \citep[e.g.,][]{pascale2025,chen2026a} and observations \citep[e.g.,][]{claeyssens2026b} find ICMF slopes consistent with $\beta = -2$. For computational studies, differences in cluster-finding algorithms can produce different samples of clusters and skew global distributions of cluster properties. For future work, it will be important to converge on a robust cluster-finding algorithm to ensure the number of false-positive detections is low.

A high fraction of star formation in massive, rapidly-forming clusters should translate to high galaxy-scale SFR variability, or ``burstiness''. Because the SFR in massive clouds can rise and drop quickly with stellar feedback, and their total number counts are relatively low, the total SFR in galaxies with massive clusters can fluctuate strongly and, subsequently, trigger burstiness indicators in observations, such as H$\alpha$-to-UV ratios \citep{faucher-giguere2018}. In CampFIRE-800, SFR variability is most extreme in low-mass galaxies with $M_{\star} \sim 10^6\,\Msun$, many of which form their entire body of stars within $\sigma_{\mathrm{age}} \lesssim 5\unit{Myr}$.
Furthermore, the characteristic star cluster mass scale in CampFIRE-800, $M_{\rm crit} \sim 10^6\,\Msun$, frequently appears across a range of host halo masses from $M_{\mathrm{vir}} \sim 10^{10}\,\Msun$ down to $\sim 5 \times 10^7\,\Msun$. Therefore, our simulation predicts that the UV luminosity of galaxies in low-mass halos may be capable of temporarily up-scattering to high values typically associated with high-mass halos and that this effect should become increasingly more important at higher redshifts \citep[see also][]{bregou2026}. 

Indeed, these results may indicate that whether or not ``galaxies'' at the $z \gtrsim 14$ redshift frontier have significant UV emission is entirely dependent on whether enough massive clusters have formed, which in turn relies on having sufficient gas content at high surface densities (or accelerations; \citealt{boylan-kolchin2025}). This effect may partially explain the surprising lack of confirmed galaxies beyond $z\sim 14.5$: at these redshifts, galaxies may consist only of at most a few star clusters with little to no additional star formation, leaving them below detection thresholds in blank fields. Lensing may therefore provide the best path to pushing to higher redshifts \citep{kokorev2026a}.

A striking prediction from our simulation is the abundance of cluster-like dwarfs---star clusters forming isolated in their own dark matter halos with little additional stellar mass in the vicinity. These clusters form predominantly early, reaching number densities of $n_{\mathrm{CLD}} \sim 1\unit{cMpc}^{-3}$ at $z\sim12$ and $\sim 3\unit{cMpc}^{-3}$ by the end of the simulation at $z\sim9$. We predict that CLDs should have extremely high SFR surface densities of $\Sigma_{\mathrm{SFR}} \gtrsim 100\,\Msun\unit{yr}^{-1}\unit{kpc}^{-2}$ and contribute $\Gamma_{\mathrm{global}} > 50\%$ of the global SFRD at $z \gtrsim 11$. Similar objects have been identified in recent cosmological simulations \citep[e.g.,][]{kimm2016,gutcke2024,taylor2025}, but this population of star cluster--galaxy hybrids is poorly understood. In our simulation, CLDs have similar masses, age spreads, and sizes to standard clusters, and their isolation is a major factor in the high overall cluster survival fractions over the course of the simulation. 

If a large population of CLDs remains bound to $z \sim 0$, they could account for a portion of the observed population of compact ultra-faint dwarfs and/or to the population of metal-poor globular clusters, which have an intriguing similar abundance locally \citep{harris2010, boylan-kolchin2017}. There is a growing observational sample of compact ultra-faint dwarf galaxies in the Local Group that bridge the size--luminosity gap between GCs and traditional dwarfs \citep[][]{pace2025,sakowska2026}, which may suggest a continuous spectrum of formation scenarios for some dwarf galaxies and globular clusters. 

At the highest redshifts, JWST has observed a significant population of compact galaxies with size and $\Sigma_{\mathrm{SFR}}$ limits consistent with our sample of cluster-like dwarfs \citep[e.g.,][]{morishita2024}. \citet{martinez2025} and \citet{cameron2026} find that high-$z$, high-$\Sigma_{\mathrm{SFR}}$ galaxies are correlated with unusual nitrogen enhancement, which may point to stellar-collision-induced massive star formation in the dense cores of clusters. If CLDs dominate the earliest epoch of galaxy formation, they may be a fundamental ``building block'' during the assembly of massive galaxies at early times. Recently, \citet{kokorev2026a} presented a faint ($M_{\mathrm{UV}} \gtrsim -17$), extremely compact ($R \lesssim 15\unit{pc}$) galaxy candidate at $z \sim 15$ identified using JWST photometry. Its redshift, isolation, compact size, and inferred stellar mass of $M_{\star} = 3\mathrm{-}5\times 10^6\,\Msun$ are accurately reproduced by high-mass cluster-like dwarfs described in our simulation. Our simulation predicts that many similarly-compact and isolated galaxies will be discovered in future deep lensing surveys at all redshifts $z \gtrsim 9$, and that they should dominate the global SFRD at $z \gtrsim 11$, with the caveat that CampFIRE-800's volume of 125 $\unit{cMpc}^3$ is not sufficiently large to probe rarer, more massive halos.

As discussed in Section \ref{sec:simulations}, resolution has non-negligible effects on our cluster properties. First, our mass resolution limits us to $M_{\mathrm{cl}} \gtrsim 4 \times 10^4\,\Msun$ clusters (corresponding to $\geq 50$ member particles of $\sim 800\,\Msun$, each). With higher mass resolution, we would likely resolve the formation of many lower-mass clusters. In our tests, the inclusion of clusters with $10\mathrm{-}49$ member particles approximately doubles the total sample of clusters at $z=8.9$, but only increases the total cluster mass by $\sim 10\%$ (due to the shallow cluster mass function, which tentatively extends to lower cluster masses). Separately, the internal structure of our clusters is limited by spatial resolution: the minimum gas kernel size $h_{\mathrm{gas}}^{\mathrm{min}} = 0.1\unit{pc}$ limits the interparticle separation at cluster birth, and the gravitational softening length $\varepsilon_{\star}=2\unit{pc}$ limits the compactness of clusters, especially after many cluster dynamical times. Higher-resolution studies will be necessary to determine if our clusters would reach even smaller sizes and higher densities than those reported in Section \ref{sec:cluster-properties:sizes-and-densities} ($R_{\mathrm{cl}} = 1\mathrm{-}10\unit{pc}$, $\Sigma_{\mathrm{cl}} = 100\mathrm{-}10^5\,\Msun\unit{pc}^{-2}$). 

We note that the apparent size/density agreement between our simulation and high-$z$ observations from \citet{claeyssens2026b} may be due to two separate resolution effects that both artificially increase cluster sizes. For our simulation, the gravitational softening artificially decreases the density of cluster cores over time, but in observations, poor resolution of the source may artificially blur the source, or combine multiple clusters into one large star-forming clump. We highlight the Cosmic Gems clusters in Figure \ref{fig:surface-density-radius} as an example of superb resolution in observations and a possible indication of a general underestimation of cluster densities in our simulation as well as some high-$z$ observations. 

Besides a simple model of Pop III stars, the simulation does not include any additional physics beyond the default implementations in FIRE-3. Some unimplemented physical processes that could influence cluster properties include magnetic fields \citep[e.g.,][]{kim2021}, close stellar encounters \citep[e.g.,][]{lahen2025a}, and black hole formation, growth, and feedback \citep[e.g.,][]{rantala2024}. These are fertile areas for future exploration to understand the emergence and properties of star clusters in the high-redshift Universe.

Our cluster-finding algorithm, \texttt{KingsDominion}, consistently identifies all instances of clustered star formation in galaxies, and false positive detections are reliably filtered out by the resolution and boundedness criteria (see Section \ref{sec:cluster_identification_and_tracking}). The $N_{\rm cl} \geq 50$ resolution criterion removes many well-defined, bound groups of star particles as well as some spurious associations embedded within larger star-forming complexes. The $\alpha_{\rm vir} < 1$ boundedness criterion removes a small subset of clusters ($\sim 2\%$ of the well-resolved sample), some of which were previously bound, and others were newly-formed stellar associations. On the sub-parsec scales of individual clusters, the precise set of star particles assigned to each density peak in step (3) of Section \ref{sec:cluster_identification_and_tracking:cluster_identification} is sensitive to the FoF linking length $l_{\rm FoF}$. We choose the fiducial value of $l_{\rm FoF} = 8\unit{pc}$ to mitigate errors on both density extremes: in low-density clusters with extended profiles, such as old CLDs, the algorithm ceases to associate particles when the density drops below $\rho_{\star} \sim 1\,\Msun\unit{pc}^{-3}$, even if the envelope extends to higher radii and lower densities (see Figure \ref{fig:zoomzoomzoom}, upper right panel). On the other hand, in extremely dense regions, such as star-forming complexes in massive galaxies, the algorithm may associate too many particles with a density peak, often resulting in a cluster that is oblate or has jagged edges. In these situations, step (2b) helps to define boundaries between multiple clusters forming in close proximity. Regardless, in the vast majority of cases, we are confident that cluster mass and kinematic estimates are reasonable.

\section{Conclusions}
\label{sec:conclusions}

In this work, we analyze cosmic star cluster formation trends in CampFIRE-800, a $z \gtrsim 9$ cosmological simulation containing a statistical sample of hundreds of $M_{\star} > 10^5\,\Msun$ galaxies, released as part of the BonFIRE/CampFIRE suite in \citet{samuel2026}. We develop custom algorithms for finding and tracking clusters in order to compute global distributions of cluster properties, and we use dark matter halo catalogs to compute the mass contributions of star clusters to their host galaxies. Our principal findings are as follows:

\begin{itemize}
    \item \textbf{High global CFE.} Cluster formation efficiency (CFE), or the fraction of star formation occurring in bound star clusters, is very high on the scale of individual galaxies and the simulation box as a whole. Instantaneous measurements of galaxies across $9 \lesssim z \lesssim 20$ yield a mass-weighted average CFE of $\Gamma \approx 78\%$, corresponding to elevated star formation rate surface densities averaging $\Sigma_{\mathrm{SFR}} \approx 20\,\Msun\unit{yr}^{-1}\unit{kpc}^{-2}$ (Fig. \ref{fig:cfe-vs-SigmaSFR}). Global CFE remains at $\Gamma_{\mathrm{global}} \gtrsim 55\%$ throughout the simulation, decreasing slowly over time as more stellar mass forms in massive, extended, low-$\Sigma_{\mathrm{SFR}}$ galaxies (Fig. \ref{fig:global-cfe}). By $z\sim 9$, approximately $75\%$ of all star formation occurred in bound clusters with $M_{\mathrm{cl}} \gtrsim 4 \times 10^4\,\Msun$.
    
    \item \textbf{Enhanced massive $\bm{(M_{\mathrm{cl}} > 10^6\,\Msun)}$ cluster formation.} The global initial cluster mass function (ICMF) is well described by a Schechter function with a very shallow slope of $\beta = -1.23$ and a truncation mass of $M_{\mathrm{crit}} \approx 3 \times 10^6\,\Msun$ (Fig. \ref{fig:cmf}; Table \ref{table:cmf-values}). This translates to an enhanced mass contribution from massive $M_{\mathrm{cl}} > 10^6\,\Msun$ clusters to the global SFRD: $\sim 50\%$ of all stars formed by $z \sim 9$ originated in clusters in this mass range (Fig. \ref{fig:global-cfe}). 
    
    \item \textbf{Cluster-like dwarfs are common among early galaxies.} Cluster-like dwarfs---star clusters that form isolated in their own dark matter halos---are common at number densities of $n_{\mathrm{CLD}} \sim 3\unit{cMpc}^{-3}$ at $z \sim 9$ (Fig. \ref{fig:number-densities}) and contribute more than half of the global SFRD at $z \gtrsim 11$ (Fig. \ref{fig:global-cfe}). These galaxies have distinctly high CFE, $\Sigma_{\mathrm{SFR}}$, and $\Sigma_{\star}$, and their clusters typically lie on the high-mass end of the global cluster mass function (Figs. \ref{fig:cmf}, \ref{fig:cfe-vs-SigmaSFR}). Approximately $35\%$ of all star formation occurred in CLDs by $z \sim 9$, roughly equal to the mass contributions from all other (``standard'') star clusters (Fig. \ref{fig:global-cfe}).
    
    \item \textbf{Massive cluster formation occurs early.} Most of the first star formation in the simulation box occurs in massive clusters (Fig. \ref{fig:mass-vs-form-time}). Massive $M_{\mathrm{cl}} > 10^6\,\Msun$ clusters are already numerous at $n \sim 0.1\unit{cMpc}^{-3}$ by $z \sim 15$, many of them in the form of cluster-like dwarfs (Fig. \ref{fig:number-densities}).
    
    \item \textbf{Simulated cluster sizes, densities, and age spreads are consistent with high-redshift observations} in, e.g., \citet{claeyssens2026b} and expectations for globular cluster progenitors (Fig. \ref{fig:surface-density-radius}). However, resolution limits prevent the simulated clusters from reaching sizes as compact as the Cosmic Gems clusters \citep{messa2024}.
\end{itemize}

These results join a growing body of literature that suggests massive, bound star clusters played a central role in galaxy formation at cosmic dawn. Additional deep lensing surveys are expected to refine our understanding of the global population of high-$z$ star clusters and their contributions to their host galaxies. Additional detections and morphology analyses of $z > 10$ galaxies will be critical for discerning the presence of cluster-like dwarfs and understanding the early assembly stages of extended galaxies. Separately, many important frontiers lie ahead in theoretical studies. Large-volume cosmological simulations are still limited by resolution to the massive end of the cluster mass function. Important physical processes, such as the formation of massive stars and black holes, are omitted from most cosmological simulations. Gas physics and stellar feedback prescriptions at very low metallicities are intimately related to the detailed properties of Pop-III-dominated star clusters and galaxies, but remain poorly understood. Improvements to simulation resolution and physics can provide more nuanced predictions of high-$z$ cluster properties and help to constrain the underlying physical processes involved in the formation of the first galaxies.

\section{Data Availability}
Data that appear in the figures are available upon reasonable request to the corresponding author.

\section*{Acknowledgments} 

CP and MBK acknowledge support from NSF grant AST-2408247; JS and MBK acknowledge support from JWST-AR-06278 from the Space Telescope Science Institute (STScI), which is operated by AURA, Inc., under NASA contract NAS5-26555; MBK further acknowledges support from HST-GO-16686, HST-AR-17028, and JWST-GO-03788 from STScI, and from the Samuel T. and Fern Yanagisawa Regents Professorship in Astronomy at UT Austin. JSB is supported by NSF grant AST-2408246.

We acknowledge the use of Claude Sonnet 5.5 \citep{Anthropic2026Sonnet55} to assist with writing scripts for generating the figures shown in this manuscript. All generated code was independently verified by the authors.


\bibliographystyle{mnras}
\bibliography{references}

\bsp	
\label{lastpage}
\end{document}